\documentclass[reprint,amsmath,amssymb,aip,jcp,superscriptaddress,longbibliography]{revtex4-2}
\usepackage{braket}
\usepackage{url}
\usepackage{hyperref}
\usepackage[capitalise]{cleveref}
\usepackage[capitalise,]{cleveref}
\usepackage{comment}
\usepackage{chemfig}
\usepackage[version=4]{mhchem}

\usepackage{bm}

\usepackage{siunitx}
\usepackage{bbold}
\usepackage{dsfont}
\usepackage{amsmath}
\usepackage{mathtools}
\usepackage[T1]{fontenc}
\usepackage[normalem]{ulem}
\usepackage{xcolor}
\allowdisplaybreaks
\DeclareSIUnit\rydberg{Ry}
\usepackage{orcidlink}
\usepackage{color}
\usepackage{listings,lstautogobble}
\usepackage{xcolor}
\usepackage{ulem}
\usepackage{booktabs}

\graphicspath{{./figures/}}

\usepackage{placeins}
\hypersetup{breaklinks,colorlinks=true,linkcolor=blue,citecolor=blue,urlcolor=blue,filecolor=blue}
\usepackage{graphicx}
\usepackage{dcolumn}
\usepackage{tikz}
\usepackage[inline]{enumitem}
\usetikzlibrary{arrows.meta, positioning, shapes, shadows, trees}
\tikzset{
    basic/.style  = {draw, text width=5cm, drop shadow, font=\sffamily, rectangle},
    root/.style   = {basic, rounded corners=2pt, thin, align=center,
                     fill=green!60},
    level 2/.style = {basic, rounded corners=6pt, thin,align=center, fill=green!30,
                     text width=9.5em},
    level 3/.style = {basic, thin, align=left, fill=pink!60, text width=6.5em}
}

\usetikzlibrary{decorations.pathmorphing,decorations.markings,decorations.pathreplacing}

\tikzset{
  el/.style={postaction={decorate},
    decoration={markings, mark=at position 0.55 with {\arrow{>}}}},
  eld/.style={double, double distance=1.3pt, postaction={decorate},
    decoration={markings, mark=at position 0.55 with {\arrow{>}}}},
  ph/.style={draw=blue, decorate,
    decoration={snake, amplitude=0.5mm, segment length=2.5pt}}
}
\newcommand{\vtx}[1]{\fill #1 circle (0.055);}

\newcommand{\Harvard}{\affiliation{Department of Chemistry and Chemical Biology, Harvard University, Cambridge, MA, USA}}

\begin{document}
\author{Moritz K. A. Baumgarten \orcidlink{0000-0002-5214-2655}}
\Harvard
\author{Hamlin Wu \orcidlink{0009-0003-3690-2938}}
\Harvard
\author{Joonho Lee \orcidlink{0000-0002-9667-1081}}
\email{joonholee@g.harvard.edu}
\Harvard

\title{Small polaron challenges in first-principles diagrammatic Monte Carlo}

\begin{abstract}
Diagrammatic Monte Carlo for first-principles electron--phonon Hamiltonians (FEP-DMC), introduced by Luo {\it et al.}, in principle gives access to numerically exact polaron ground states. Its efficiency depends on the reference state of the diagrammatic expansion and the sampled projection amplitude. 
Here, we derive a sum rule for the imaginary-time evolution of sampled projection amplitudes.
For the connected projection amplitude sampled in conventional DMC and a reduced ensemble sampled in FEP-DMC, the rule prescribes that the estimator must pass below the ground-state energy before it can converge.
We showcase this on strongly coupled hole polarons in \ce{LiF} and \ce{NaCl}.
For the hole polaron in \ce{LiF} the average sign in the bare frame expansion decays before this undershoot is fully resolved. 
We introduce D2-DMC, which expands around a displaced phonon vacuum and can absorb the classical lattice response into the reference. 
The method remains exact in the infinite imaginary-time limit and alleviates the sign problem for the strongly coupled systems studied here. 
D2-DMC yields a binding energy of $-1.94(1)~\mathrm{eV}$ for the hole polaron in \ce{LiF}, agreeing with recent variational and perturbative results and $0.32~\mathrm{eV}$ above the published FEP-DMC energy. For the hole polaron in \ce{NaCl} we find a binding energy of $-0.61(1)~\mathrm{eV}$ and, in the intermediate coupling regime, we find a binding energy of $-0.39(2)~\mathrm{eV}$ for the electron polaron in \ce{LiF}, which is in agreement with the FEP-DMC value. 
\end{abstract}
\maketitle

\section{Introduction}

Charge carriers moving through a polarizable lattice are dressed by the induced lattice distortion to form polarons.~\cite{landau1933electron,franchini_polarons_2021,giustino_electron-phonon_2017} 
Polarons govern charge transport and carrier lifetimes in semiconductors and insulators. 
The properties of a polaron depend on the material hosting it, characterized by electronic bands, phonon bands, and electron--phonon coupling. These quantities are readily available from first-principles calculations.~\cite{giustino_electron-phonon_2017,sio_polarons_2019,sio_ab_2019,lee_facile_2021,dai_polarons_2025}
Describing polaron properties directly from the first-principles Hamiltonian poses one of the greatest computational challenges, as even model Hamiltonians~\cite{frohlich_electrons_1954, holstein_studies_1959} have been difficult.

Among many-body methods, diagrammatic Monte Carlo (DMC)~\cite{prokofev_polaron_1998, mishchenko_diagrammatic_2000} has emerged as an unbiased method that can tackle a wide range of polaron problems.~\cite{mishchenko_diagrammatic_2005,mishchenko_optical_2003,marchand_sharp_2010,mishchenko_diagrammatic_2014,mishchenko_mobility_2015,hahn_diagrammatic_2018,mishchenko_polaron_2019} 
The method relies on imaginary-time propagation, where one approaches the ground state at a sufficiently large imaginary time.
Luo {\it et al.} recently developed a DMC method for first-principles electron--phonon Hamiltonians (FEP-DMC).~\cite{luo_first-principles_2025} 
FEP-DMC relies on a compression of the electron--phonon coupling matrix elements~\cite{luo_data-driven_2024} and an $N_\mathbf k$-independent sampling scheme that uses momentum conservation. 
In multiband systems, diagram weights are generally not positive, so the projection time is limited by a corresponding sign problem.
Luo {\it et al.} address this by summing over the band degrees of freedom for each diagram instead of sampling them. 
Contributions of opposite sign that differ only in their band index hence cancel rather than adding to noise.
Even with this band summation performed exactly, weights are still not positive in general, and the remaining sign problem grows with diagram order. 
With these developments, Luo {\it et al.} enabled numerically exact polaron calculations for real materials.

Among the materials they studied, the hole polaron in \ce{LiF} belongs to the strong-coupling limit and is a small polaron. For this system, recent variational, perturbative, and exact diagonalization results~\cite{robinson_ab_2025,mahajan_structure_2025,baumgarten_scalable_2026} lie about $0.3$ eV above the published FEP-DMC formation energy.
In this work, we extend FEP-DMC to a symmetry-broken reference suited for small polarons. We use the resulting DMC method to examine this difference in formation energies.

As DMC relies on diagrammatic expansions with respect to perturbation order in electron--phonon coupling, diagrammatic summation for weakly bound polarons converges quickly, and only diagrams of a few orders contribute to the ground state. 
However, in the strong-coupling regime, this is not true, and the ground state requires many higher-order diagrams.
The diagram order required to represent the phonon cloud grows with interaction strength and projection time, and so does the sign problem.~\cite{carlstrom2021strong}
Because electron correlation problems face similar limitations, state-of-the-art DMC methods have developed new diagrammatic summations with broken-symmetry reference states.~\cite{spada_high-order_2023,garioud_symmetry-broken_2024}  
We incorporate this idea into FEP-DMC and show the effectiveness of broken-symmetry reference states.

We also derive an area sum rule for imaginary-time energy estimators. For the projection amplitude sampled in FEP-DMC, the energy estimator must undershoot the ground-state energy before it converges, given that the number of electronic bands is not larger than the degeneracy of the ground state.
For the hole polaron in \ce{LiF}, we find that the average sign of the bare expansion decays during this undershoot, before any of the estimators discussed here have converged to the ground state.
To overcome this limitation of the bare expansion, we repartition the Hamiltonian by shifting the phonon vacuum, which keeps the average diagram order small while leaving existing DMC machinery intact. We call this method D2-DMC. The method allows us to report numerically exact polaron binding energies and finite-size extrapolations for hole polarons in \ce{LiF}, which agree with other variational methods, as we shall see. 

This paper is organized as follows: In~\cref{sec:theory}, we review bare-frame DMC for electron--phonon systems (\cref{subsec:review}) and energy estimators and projection amplitudes (\cref{subsec:estimators}) used with it. We then derive a sum rule for the imaginary-time evolution of these energy estimators (\cref{subsec:sumrule}) and introduce D2-DMC (\cref{subsec:d2dmc}).
Computational details follow in~\cref{sec:comp_details}.
In~\cref{sec:results}, we showcase the sum rule for the Holstein model with dispersive phonons (\cref{subsec:holstein}).
\Cref{subsec:challenges} compares the bare and displaced expansions for the \ce{LiF} hole polaron, and showcases how the sign problem limits the projection time in the bare frame.
We compare D2-DMC polaron binding energies in the thermodynamic limit with published FEP-DMC values, where available, for the hole polarons in \ce{LiF} and \ce{NaCl} and the electron polaron in \ce{LiF} in~\cref{sec:abinitio}. We conclude our discussion in \cref{sec:conclusions}.

\section{Theory} \label{sec:theory}
We first briefly summarize conventional (bare-frame) DMC before discussing our broken-symmetry extension. 

\subsection{Review of bare-frame DMC} \label{subsec:review}
The first-principles electron--phonon Hamiltonian reads,

\begin{align} \label{eq:hamiltonian}
\begin{split}
    \hat{H} =  &\underbrace{\underbrace{\sum_{n\mathbf{k}} \varepsilon_{n\mathbf{k}} c_{n\mathbf{k}}^\dagger c_{n\mathbf{k}}}_{=\hat{h}} + \sum_{\nu\mathbf{q}} \omega_{\nu\mathbf{q}} b^\dagger_{\nu\mathbf{q}} b_{\nu\mathbf{q}} }_{=\hat{H}_0}  \\
    &+ \underbrace{\frac{1}{\sqrt{N_\mathbf{k}}}\sum_{\mathbf{k} \mathbf{q}mn\nu} g_{mn}^\nu(\mathbf{k}, \mathbf{q}) c_{m\mathbf{k}+\mathbf{q}}^\dagger c_{n\mathbf{k}} \left( b_{\nu-\mathbf{q}}^\dagger + b_{\nu\mathbf{q}} \right)}_{=\hat{V}},
\end{split}
\end{align}
where $b_{\nu \mathbf{q}}$ and $c_{n\mathbf{k}}$ are phonon and electron annihilation operators, $\varepsilon_{n\mathbf{k}}$ are Kohn--Sham bands, $\omega_{\nu\mathbf{q}}$ are phonon bands, and $g_{mn}^\nu(\mathbf{k},\mathbf{q})$ are electron--phonon coupling matrix elements, computed from density-functional perturbation theory.~\cite{baroni_phonons_2001,giustino_electron-phonon_2007,giustino_electron-phonon_2017,dai_polarons_2025} This choice of partitioning of $\hat{H}=\hat{H}_0 + \hat{V}$ as shown in~\cref{eq:hamiltonian} used in FEP-DMC will be referred to as the bare frame. 

DMC obtains the ground state via imaginary time evolution, where the imaginary time propagator is expanded in the interaction picture, 
\begin{align}
    &\mathrm{e}^{-\tau \hat{H}} = 
    \sum_{m\geq 0} \left(-1\right)^m \int_{0<\tau_1 <\ldots<\tau_m<\tau} \mathrm{d}\tau_1 \ldots \mathrm{d}\tau_m \nonumber \\*
    &\quad\times \mathrm{e}^{-(\tau - \tau_m)\hat{H}_0} \hat{V}\mathrm{e}^{-(\tau_m - \tau_{m-1})\hat{H}_0}\hat{V}\ldots \hat{V}\mathrm{e}^{-\tau_1\hat{H}_0}, \label{eq:interaction_picture_prop}
\end{align}
where the expansion order $m$ counts how many times the perturbation $\hat{V}$ acts on the unperturbed system described by $\hat{H}_0$.
DMC then samples a projection amplitude, $A(\tau)$,
\begin{equation}\label{eq:generic_amplitude}
    A(\tau) = \sum_n a_n e^{-\tau E_n},\qquad a_0 \neq 0,
\end{equation}
where $E_0$ is the exact ground-state energy and all other $E_n>E_0$ depend on the amplitude sampled.
This projection amplitude provides a proxy to estimate the energy at $\tau$ via
\begin{align} \label{eq:log_deriv_A}
    E_A(\tau) = -\partial_\tau \ln A(\tau).
\end{align}
One can show that the energy obtained from~\cref{eq:log_deriv_A} approaches the ground state energy $E_0$ for $\tau\to\infty$.
We will discuss this further in~\cref{subsec:estimators,subsec:sumrule}. 
In the rest of this manuscript, we will report polaron binding energies, resulting from shifting~\cref{eq:log_deriv_A} by the conduction band minimum (valence band maximum, or VBM) for electron (hole) polarons.

A simple choice for a projection amplitude is 
\begin{equation} \label{eq:diagonal}
    Z(\tau) = \sum_{n\in\mathcal{B}} \langle n\mathbf{k}_0 | \mathrm{e}^{-\tau \hat{H}} |n\mathbf{k}_0\rangle,
\end{equation}
where $\mathcal{B}$ is the band manifold kept in the Hamiltonian. For multiband, {\it ab initio} systems, tracing over $\mathcal{B}$ is preferred over additionally sampling the band index.
Since each term has the same state on both sides of $\mathrm{e}^{-\tau\hat{H}}$, we call $Z$ and amplitudes of this form diagonal amplitudes.
To express $Z(\tau)$ in terms of computable quantities, we
insert \cref{eq:interaction_picture_prop} into \cref{eq:diagonal} and integrate out phonon operators via Wick's theorem.~\cite{wick_evaluation_1950,mahan_many-particle_2000} 
\begin{figure}
    \centering
    \includegraphics[width=\linewidth,page=1]{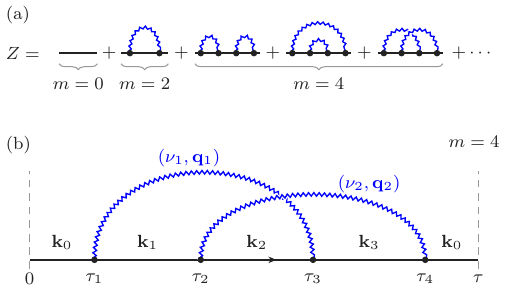}
    \caption{Diagrammatic representation of \cref{eq:wide_z}. 
    (a) Contributions up to $m=4$, including all three possible pairings of four vertices. Here $m=2p$, where $p$ is the number of phonon lines.
    Each diagram is summed over phonon labels and integrated over ordered vertex times.
    (b) Detailed depiction of a diagram contributing to the expansion shown in (a) of order $m=4$. Dashed lines mark the boundaries at $0$ and $\tau$. The carrier (black line) changes momentum at each vertex (black dot), where a phonon line (blue) is created or annihilated. 
    }
    \label{fig:diagram_expansion}
\end{figure}
Then, one finds that only even orders survive $m = 2p$, leading to
\begin{align}
\begin{split} \label{eq:wide_z}
    Z(\tau) &= \sum_{p\geq0}  \sum_{\pi \in \mathcal{P}_{2p}} \sum_{\{\nu_l,\mathbf{q}_l\}} \int_{0<\tau_1 < \ldots<\tau_{2p} <\tau} \mathrm{d}^{2p}\tau \\
    &\quad\times\frac{1}{N_\mathbf{k}^p} \prod_{l=1}^p D(\omega_{\nu_l,\mathbf{q}_l}, \tau_{b_l} - \tau_{a_l}) \\
    &\quad\times\sum_{n\in\mathcal{B}} \langle n\mathbf{k}_0 | \mathrm{e}^{-(\tau - \tau_{2p})\hat{h}} \hat{\Phi}^{(2p)} \mathrm{e}^{-(\tau_{2p} - \tau_{2p-1})\hat{h}} \\
    &\quad\cdots \hat{\Phi}^{(1)} \mathrm{e}^{-\tau_{1}\hat{h}}|n\mathbf{k}_0\rangle,
\end{split}
\end{align}
where $D(\omega, \tau) = \exp(-\tau \omega)$ is a free phonon propagator, $\mathcal{P}_{2p}$ is the set of pairings of the $2p$ vertices into arcs $l = (a_l, b_l)$ with $a_l < b_l$, and the vertex $\hat{\Phi}^{(j)}$ reads
\begin{align}
    \hat{\Phi}^{(j)} = \sum_{\mathbf{k}mn} g_{mn}^{\nu_l}\left(\mathbf{k},\pm \mathbf{q}_l\right) c_{m \mathbf{k}\pm \mathbf{q}_l}^\dagger c_{n\mathbf{k}},
\end{align}
with the arc $l$ attached to vertex $j$. 
The upper sign applies at the earlier end of the arc and the lower sign at its later end. 
Each term contributing to \cref{eq:wide_z} can be identified as a diagram (\cref{fig:diagram_expansion}), defined by a configuration $\mathcal{C} = \left(p,\pi,\{\nu_l,\mathbf{q}_l\}_{l=1}^p, \{\tau_j\}^{2p}_{j=1} \right)$. Since \cref{eq:wide_z} involves factorially many terms for each of $p$, we use Metropolis--Hastings sampling from a distribution defined by the absolute value of weights $W(\mathcal{C})$, 
\begin{align}\label{eq:bare_weight_main}
\begin{split}
    W(\mathcal{C}) &= \frac{1}{N_\mathbf{k}^p} \prod_{l=1}^p D(\omega_{\nu_l\mathbf{q}_l}, \tau_{b_l} - \tau_{a_l}) \\
    &\quad\times\operatorname{Tr}_\mathcal{B}\Big[\mathrm{e}^{-(\tau - \tau_{2p}) \varepsilon_{\mathbf{k}_0}}\, g^{\nu_{l(2p)}}(\mathbf{k}_{2p-1}, \mathbf{k}_0 - \mathbf{k}_{2p-1}) \\
    &\quad\times\mathrm{e}^{-(\tau_{2p} - \tau_{2p-1}) \varepsilon_{\mathbf{k}_{2p-1}}} \cdots g^{\nu_{l(2)}}(\mathbf{k}_1, \mathbf{k}_2 - \mathbf{k}_1) \\
    &\quad\times\mathrm{e}^{-(\tau_2 - \tau_1)\varepsilon_{\mathbf{k}_1}}\, g^{\nu_{l(1)}}(\mathbf{k}_0, \mathbf{k}_1 - \mathbf{k}_0)\, \mathrm{e}^{-\tau_1 \varepsilon_{\mathbf{k}_0}} \Big],
\end{split}
\end{align}
where $l(j)$ is the arc vertex $j$ belongs to, and inside the band trace $\varepsilon_\mathbf{k}$ and $g^\nu(\mathbf{k},\mathbf{q})$ represent $N_b\times N_b$ matrices with $N_b$ the number of bands. Since the band indices are traced out here, they are not part of the configuration space and are fully contracted to form the weight. For a complete discussion on the update rules used to sample the diagrams, we refer the reader to Ref.~\onlinecite{mishchenko_diagrammatic_2000}.
Next, we discuss how to extract the ground-state energy from the sampled projection amplitude.

\subsection{Energy estimators}\label{subsec:estimators}

To keep the notation light, we suppress band and phonon-mode indices in this section and consider a single bare-carrier reference state $|\phi_0\rangle$.
The band trace in~\cref{eq:diagonal} is a sum of such diagonal amplitudes, one per band, so the conclusions below carry over to it term by term.
Evaluating~\cref{eq:log_deriv_A} using $A=Z$ one arrives at 
\begin{align}\label{eq:EZ_spectral}
    E_Z(\tau)=\frac{\sum_n|\langle\Psi_n|\phi_0\rangle|^2\,\mathrm{e}^{-E_n\tau}\,E_n}{\sum_n|\langle\Psi_n|\phi_0\rangle|^2\,\mathrm{e}^{-E_n\tau}},
\end{align}
where $\{|\Psi_n\rangle, E_n\}$ are eigenpairs of $\hat{H}$, and $|\phi_0\rangle$ is a reference state with finite overlap with the ground state. 
\cref{eq:EZ_spectral} is an average of the eigenvalues with non-negative weights. $E_Z(\tau)$ therefore stays above $E_0$, decreases monotonically in $\tau$, and converges to $E_0$ for $\tau\to\infty$. It is hence a variational upper bound at every $\tau$. 
In practice, $E_Z(\tau)$ is not evaluated via~\cref{eq:EZ_spectral}, but rather via an ensemble average over the sampled diagrams.~\cite{mishchenko_diagrammatic_2000} We provide more details in~\cref{sec:estimators_sm}.

As mentioned above, the projection amplitude is not unique.
The diagonal amplitude $Z$ starts and ends the projection with a bare carrier.
\begin{figure}
    \centering
    \includegraphics[width=\linewidth]{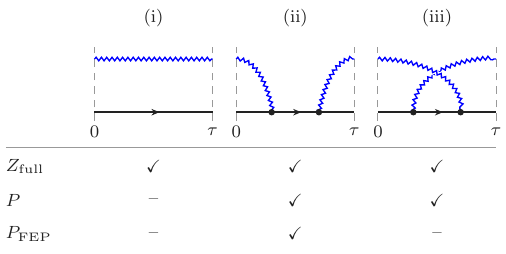}
    \caption{Diagrams with one external phonon. 
    The boundary state $c^\dagger_{\mathbf{p}}b^\dagger_{\mathbf{q}}|0\rangle$ is created at $0$ and annihilated at $\tau$. 
    (i) The phonon propagates freely (spectator phonon).
    (ii) The external phonon is absorbed by the carrier before being re-emitted.
    (iii) The same external phonon may be emitted before being absorbed by the carrier, depending on the vertex insertion times. 
    For each class, internal phonon lines can be added to generate viable diagrams.
    The table lists which of these classes are contained in each amplitude.
    }
    \label{fig:diagram_external}
\end{figure}
More generally, the carrier can be accompanied by $N$ external phonons at both ends,
\begin{align}
\begin{split}
    &Z_N(\mathbf{k},\tau ;\mathbf{q}_1,\ldots,\mathbf{q}_N)\\
    &=  \langle 0 | b_{\mathbf{q}_N}(\tau) \ldots b_{\mathbf{q}_1}(\tau) c_{\mathbf{p}}(\tau) c^\dagger_{\mathbf{p}}(0) b^\dagger_{\mathbf{q}_1}(0) \ldots b^\dagger_{\mathbf{q}_N}(0) | 0\rangle,
\end{split}
\end{align}
where the carrier momentum follows from the total crystal momentum $\mathbf{k}$,
\begin{align}
    \mathbf{p} = \mathbf{k} - \sum_{j=1}^N \mathbf{q}_j.
\end{align}
The overlap of the bare carrier reference and the ground state shrinks with coupling strength as the ground state becomes increasingly dressed by phonons. Sampling boundary states that already contain some phonons therefore accelerates convergence. 
From here on, we write the momentum argument of $Z$ explicitly.
Summing over all sectors gives the full amplitude
\begin{align}
    Z_\mathrm{full}(\mathbf{k},\tau) = Z(\mathbf{k},\tau) + \sum_{N\geq1}\,\sideset{}{'}\sum_{\mathbf{q}_1\ldots\mathbf{q}_N} Z_N(\mathbf{k},\tau;\mathbf{q}_1,\ldots,\mathbf{q}_N),
\end{align}
where the primed sum counts every set of external phonons once.

In a diagram of $Z_N$, each external phonon line either couples to the carrier or propagates freely from $0$ to $\tau$ (\cref{fig:diagram_external}).
In the second case, the line is disconnected from the rest of the diagram, and we call it a spectator.
A spectator only multiplies the weight by its free propagator $\exp(-\omega_{\mathbf{q}}\tau)$.
For a single external phonon, separating the two cases gives
\begin{align}\label{eq:Z1_decomp}
    Z_1(\mathbf{k},\tau;\mathbf{q}) = \bar{Z}_1(\mathbf{k},\tau;\mathbf{q}) + \mathrm{e}^{-\omega_{\mathbf{q}}\tau}\,Z(\mathbf{k}-\mathbf{q},\tau),
\end{align}
where $\bar{Z}_1$ contains all diagrams without a spectator.
The second term is the diagonal amplitude of a carrier at momentum $\mathbf{k}-\mathbf{q}$, times the propagator of the spectator.
For general $N$, one finds $\bar{Z}_N$ to be an alternating sum of diagonal amplitudes with fewer external phonons, and a factor of $-\mathrm{e}^{-\omega_{\mathbf{q}}\tau}$ for every spectator removed (\cref{eq:gf_inv}).

Mishchenko {\it et al.}~\cite{mishchenko_diagrammatic_2000} drop all diagrams with spectators and sample the \emph{connected} amplitude,
\begin{align}\label{eq:P_def}
    P(\mathbf{k},\tau) = Z(\mathbf{k},\tau) + \sum_{N\geq1}\,\sideset{}{'}\sum_{\mathbf{q}_1\ldots\mathbf{q}_N}\bar{Z}_N(\mathbf{k},\tau;\mathbf{q}_1,\ldots,\mathbf{q}_N),
\end{align}
where $\bar{Z}_N$ is the spectator-free part of $Z_N$.
For $\tau\to\infty$ this is harmless, since every spectator carries a factor $\exp(-\omega_{\mathbf{q}}\tau)$.
At finite $\tau$, however, $P$ loses the lower bound.
By \cref{eq:Z1_decomp}, $\bar{Z}_1$ is the difference of two diagonal amplitudes.
$P$ is therefore a sum of exponentials whose coefficients have both signs, and hence $E_P$ can pass below $E_0$.
We discuss this in more detail in~\cref{subsec:fixed_endpoint_est}.

FEP-DMC, as implemented in \texttt{Perturbo},~\cite{luo_fepdmc_code} samples only part of $P$, which we call $P_\text{FEP}$.
It requires all external phonons to be absorbed before any external phonon is emitted, and drops the remaining diagrams [type (iii) in~\cref{fig:diagram_external}].
Each dropped diagram carries a factor $\mathrm{e}^{-\omega_{\mathbf{q}}\tau}$, so $P_\text{FEP}$ has the same value at $\tau=0$ and the same ground-state weight as $P$.

\subsection{Area sum rules and lack of variational bound}\label{subsec:sumrule}
The loss of the variational bound for either of these amplitudes built from the connected and the FEP ensemble can be made quantitative with a sum rule for the area under the imaginary-time energy estimator. 
Consider a generic projection amplitude, $A(\tau)$ (\cref{eq:generic_amplitude}),
with $A(\tau)>0$ for all $\tau$ and a non-zero ground-state coefficient $a_0$.
Its estimator satisfies,
\begin{equation}
 E_A(\tau)-E_0=-\partial_\tau\ln[\mathrm{e}^{E_0\tau}A(\tau)],   
\end{equation}
and integrating over $\tau$ gives
\begin{align}
      \int_0^{\tau}\mathrm{d}\tau'\,\left[E_A(\tau')-E_0\right]&=\ln A(0)-\ln\left[\mathrm{e}^{E_0\tau}A(\tau)\right],\label{eq:area_running}\\
      \int_0^\infty\mathrm{d}\tau\,\left[E_A(\tau)-E_0\right]&=\ln A(0)-\ln a_0 .\label{eq:area_sumrule}
\end{align}
We call these the area sum rules.

For the diagonal amplitude $Z$, one finds $Z(0)=\langle\phi_0|\phi_0\rangle=1$, and the ground-state coefficient is $z_0\equiv|\langle\Psi_0|\phi_0\rangle|^2$, the ground-state weight of the reference.
Hence,~\cref{eq:area_sumrule} yields
\begin{equation}\label{eq:area_z}
    \int_0^\infty\mathrm{d}\tau\,\left[E_Z(\tau)-E_0\right]=-\ln z_0.
\end{equation}
This area is in line with a monotonic approach from above in $\tau$, as expected for a diagonal amplitude.

For the connected amplitude, we need the two inputs of \cref{eq:area_sumrule}, the initial value $P(0)$ and the ground-state coefficient $p_0$.
At $\tau=0$, the amplitudes $Z_1$ and $Z$ in \cref{eq:Z1_decomp} are just the norms of boundary states, and both equal one, leading to $\bar{Z}_1(\mathbf{k},0;\mathbf{q})=0$. The same holds in every sector with external phonons,
\begin{equation}
    \bar{Z}_N(\mathbf{k},0;\mathbf{q}_1,\ldots,\mathbf{q}_N)=0
\end{equation}
for $N\geq1$, which we derive in~\cref{subsec:fixed_endpoint_est}.
Therefore, only the first term of \cref{eq:P_def} survives, and $P(0)=Z(0)=1$.
For $\tau\to\infty$, every sector contributes the ground-state weight of its boundary state $c^\dagger_{\mathbf{p}}b^\dagger_{\mathbf{q}_1}\cdots b^\dagger_{\mathbf{q}_N}|0\rangle$.
Removing the spectators does not change this weight, since each spectator term carries an extra factor $\mathrm{e}^{-\omega_{\mathbf{q}}\tau}$ and decays faster than $\mathrm{e}^{-E_0\tau}$.
The boundary states form a complete orthonormal basis of the crystal-momentum sector, so for a non-degenerate ground state the weights add up to $p_0=1$.
Mishchenko {\it et al.} used this completeness relation to show that $P$ approaches $\mathrm{e}^{-E_0\tau}$ with unit weight~\cite{mishchenko_diagrammatic_2000}.
With $P(0)=1$ and $p_0=1$, both terms on the right-hand side of \cref{eq:area_sumrule} vanish, and
\begin{equation}\label{eq:area_zero}
    \int_0^\infty\mathrm{d}\tau\,\left[E_P(\tau)-E_0\right]=0.
\end{equation}
Since $P_\text{FEP}$ has the same initial value and ground-state weight as $P$ (\cref{subsec:estimators}), \cref{eq:area_zero} holds for $P_\text{FEP}$ as well.

\Cref{eq:area_zero} forces the energy estimator for $P$ and $P_\text{FEP}$ to go below $E_0$ at some $\tau$.
Every diagram of $\bar{Z}_N$ has at least two vertices and hence two time integrals, so it is $\mathcal O(\tau^2)$ and contributes neither to $P(0)$ nor to its slope.
The estimator therefore starts at the bare carrier energy.
For any nonzero coupling, the bare carrier is not an eigenstate, and its energy lies strictly above $E_0$.
The estimator thus collects positive area at small $\tau$.
Since the total area vanishes, it must collect exactly as much negative area later, and it can do so only by passing below $E_0$.
The same argument applies to $P_\text{FEP}$.

For a $d$-fold degenerate ground state, the same argument yields $p_0=d$.
With the multiband trace, $P(0)$ equals the number of electronic bands $N_b$, and the right-hand side of \cref{eq:area_zero} becomes $\ln(N_b/d)$. 
For $N_b\leq d$ the undershoot must exist, while for $N_b > d$ it only may.
For the hole polarons in \ce{LiF} and \ce{NaCl} the ground state is triply degenerate due to the cubic symmetry of the crystal,~\cite{luo_first-principles_2025} such that $N_b = d$. As a result, the integral in~\cref{eq:area_sumrule} still vanishes. 

\subsection{D2-DMC}\label{subsec:d2dmc}
At strong coupling, the bare carrier is a poor reference.
Its ground-state weight $z_0$ is small, so by~\cref{eq:area_z} a diagonal amplitude needs long projection times, and the large expectation of $\hat{V}$ in the ground state drives up the diagram order and the sign problem (derived in~\cref{sec:mean-diagram-order}).
A remedy is a partitioning of $\hat{H}=\hat{H}_0 + \hat{V}$ that reduces the expectation of $\hat{V}$ in the ground state.
Reorganizing a diagrammatic series around a dressed or shifted reference is an established strategy in DMC.~\cite{prokofev_bold_2007,rossi_shifted-action_2016,carlstrom2021strong}

One such partitioning follows from a displacement of the phonon vacuum via a unitary 
\begin{align}
    \hat{\mathcal{D}}(B) = \exp\left( \sum_{\nu \mathbf{q}} B_{\nu \mathbf{q}}b^\dagger_{\nu \mathbf{q}} - \mathrm{h.c.} \right),
\end{align} 
transforming
\begin{equation} \label{eq:phonon_displacement}
    \hat{\mathcal{D}}^\dagger(B) b_{\nu\mathbf{q}} \hat{\mathcal{D}}(B)= b_{\nu \mathbf{q}} + B_{\nu \mathbf{q}}.
\end{equation}
Displacements of this kind are not novel to polaron literature and are routinely used in weak and strong coupling theories.~\cite{landau1933electron,landau1948effective,lee_motion_1953,lang_kinetic_1963,lee_facile_2021}
Since $\hat{\mathcal{D}}(B)$ is unitary, the spectrum of $\hat{H}$ is unchanged under the transformation, and we may repartition as
\begin{align}
    \tilde{H} = \hat{\mathcal{D}}^\dagger(B) \hat{H} \hat{\mathcal{D}}(B)= \tilde{H}_0 + \tilde{V}.
\end{align}
The vacuum displacement shifts the electronic one-body term by a lattice-dressing term $\frac{1}{\sqrt{N_\mathbf{k}}}\sum g_{mn}^\nu(\mathbf{k},\mathbf{q})\left( B_{\nu \mathbf{q}} + B^*_{\nu-\mathbf{q}}\right) c_{m \mathbf{k}+\mathbf{q}}^\dagger c_{n\mathbf{k}}$ and generates a constant $\sum \omega_{\nu\mathbf{q}} |B_{\nu\mathbf{q}}|^2$ term.
Additionally, the phonon energy generates terms linear in $b^{(\dagger)}$, which create or annihilate a single phonon without changing the carrier state.
A full description of this similarity-transformed Hamiltonian is provided in~\cref{sec:digrammatics_sm}.

A natural choice for $B$ follows from the Davydov D2 ansatz,~\cite{davydov_theory_1973,zhao_hierarchy_2023} the product of a carrier state and a phonon state,
\begin{align} \label{eq:d2_reference}
    |\Phi_{\mathrm{D2}}\rangle = \sum_{n\mathbf{k}}A_{n\mathbf{k}} c_{n\mathbf{k}}^\dagger 
    \hat{\mathcal{D}}(B_{})
    |0\rangle,
\end{align}
where $|0\rangle$ is the undisplaced vacuum on the joint electron--phonon Hilbert space, and carrier amplitudes $A_{n\mathbf{k}}$ and coherent displacements $B_{\nu\mathbf{q}}$ are variational parameters. 
The displacement transformation deliberately breaks translational symmetry: neither the full nor the connected ensemble sampled in conventional DMC can represent a localized lattice distortion. 
In the bare frame, every diagram has to rebuild the coherent lattice displacement from bare phonons.
Combinatorially many bare-phonon configurations contribute weight to a strongly displaced coherent state, and DMC must sample all of them, leading to large diagram orders.
Dressing the carrier propagators with the classical lattice response instead drastically lowers the diagram order.

This reorganization of $\hat{H}$ is effective for strongly coupled systems, but may be unfavorable for weakly coupled systems. 
The implicit crystal-momentum projection in FEP-DMC restricts the dynamics to a certain symmetry sector and prescribes that only states within a given crystal momentum may participate in the imaginary-time evolution. 
This is not given after displacing the phonon vacuum via~\cref{eq:phonon_displacement}. 
From~\cref{eq:generic_amplitude} one can see that the rate of convergence is directly bounded by the ground-state--first-excited-state energy difference. Once the symmetry projection is removed, this energy difference shrinks, making it necessary to project up to high imaginary times $\tau$ for convergence. 
This also means that projection rate depends on the density of $\mathbf{k}$-mesh. Finer $\mathbf{k}$-meshes usually allow for finer energy spacings in eigenstates, which can be seen, for example, by looking at the polaron dispersion of a weakly coupled carrier. 
Hence, D2-DMC may converge \emph{slower} than FEP-DMC in the weak coupling regime.

To summarize, the expansion sampled by D2-DMC mirrors the bare FEP-DMC expansion, with two notable differences: diagrams no longer conserve crystal momentum, and the bare carrier propagator is associated with lattice-dressed orbitals. 
These orbitals are obtained from diagonalizing the electronic part of $\tilde{H}_0$ at $\mathcal{O}(N_\mathbf{k}^3 N_b^3)$ cost. 
D2-DMC numbers reported here are obtained from sampling the diagonal amplitude $\langle\Phi_{\mathrm{D2}}|\mathrm{e}^{-\tau\hat{H}}|\Phi_{\mathrm{D2}}\rangle$ rather than a connected one, so its estimator is bounded by $E_0$ (\cref{subsec:estimators}).
In practice, contracting the matrix product in the weight computation scales as $\mathcal{O}(N_\mathbf{k}^2 N_b^2)$ per vertex in each diagram and dominates the run time. 

\section{Computational details} \label{sec:comp_details}
The \ce{LiF} hole Hamiltonian was generated from intermediate data published by Ref.~\onlinecite{luo_first-principles_2025}. Matrix elements for the \ce{NaCl} hole polaron and \ce{LiF} electron Hamiltonian were generated with \texttt{Quantum Espresso},~\cite{giannozzi_quantum_2009, giannozzi_advanced_2017} \texttt{Wannier90},~\cite{pizzi_wannier90_2020} and an in-house version of \texttt{Perturbo}.~\cite{zhou_perturbo_2021} For details we refer the reader to~\cref{sec:comp_details_sm}.
The Debye--Waller term is absent by construction, as the present work focuses on a numerically exact diagonalization of the Hamiltonian given in~\cref{eq:hamiltonian} and comparability with previous work.~\cite{luo_first-principles_2025,baumgarten_scalable_2026}
The D2-DMC Monte Carlo sampling and update rules are described in~\cref{sec:sampling}.
FEP-DMC results were obtained from the D2-DMC code by setting $B_{\nu\mathbf{q}} = 0$ and sampling the FEP ensemble correspondingly according to an expanded set of rules. We verified our sampler on four-site Holstein models with and without phonon dispersion, where $E_P$ and $E_{P_\text{FEP}}$ can be computed exactly. 

\section{Results and discussion}\label{sec:results}
\subsection{Four-site Holstein model with dispersive phonons}\label{subsec:holstein}
\begin{figure}
    \centering
    \includegraphics[width=\linewidth]{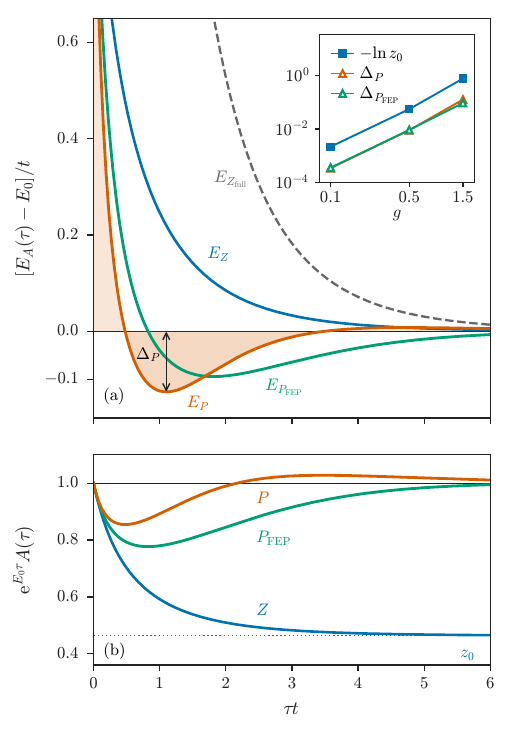}
    \caption{
    Energy estimators and the area sum rule for a four-site Holstein model with dispersive phonons,~\cite{bonca_dynamic_2021} 
    with $\omega_q = 1 + 0.3 \cos q$, via exact diagonalization. 
    (a) $E_A(\tau)-E_0$ for $A=Z$, $A=Z_\mathrm{full}$, $A=P$, $A=P_\text{FEP}$ at $g=1.5$. 
    Inset: undershoots $\Delta_P$ and $\Delta_{P_\text{FEP}}$, and $-\ln z_0$ versus $g$. 
    (b) Rescaled amplitudes $\mathrm{e}^{E_0\tau}A(\tau)$ for $A=Z$, $A=P$, and $A=P_{\text{FEP}}$ at the same coupling. 
    }
    \label{fig:estimators}
\end{figure}

We illustrate our theoretical analysis using a one-dimensional Holstein model with dispersive phonons.~\cite{bonca_dynamic_2021}
A single-electron band with nearest-neighbor hopping $t$ couples locally, with strength $g$, to phonons with dispersion $\omega_q = 1 + 0.3\cos q$.
We use four sites with periodic boundary conditions, measure energies in units of $t$, and set the crystal momentum to $k=0$.
The system is small enough that we can compute all amplitudes by exact diagonalization (ED).
The Hamiltonian and the truncation of the phonon space are given in~\cref{sec:model_sm}.

\Cref{fig:estimators}(a) shows the four estimators at $g=1.5$.
$E_Z$ and $E_{Z_\mathrm{full}}$ approach $E_0$ from above, as they must for diagonal amplitudes and their sums.
$E_P$ and $E_{P_\text{FEP}}$ instead drop below $E_0$ before they converge, as \cref{eq:area_zero} requires.
For $E_P$, the shaded areas above and below $E_0$ cancel.
At this coupling, $E_P$ crosses $E_0$ twice before it finally converges from above.
We call the depth of the dip the undershoot, $\Delta_P$ and $\Delta_{P_\text{FEP}}$.
The sum rule fixes only the net area, not the dip depth, which depends on the coupling.
The inset shows that both undershoots grow with $g$.

\Cref{fig:estimators}(b) shows the same behavior in terms of the amplitudes.
By \cref{eq:area_running}, $\ln[\mathrm{e}^{E_0\tau}A(\tau)]$ equals $\ln A(0)$ minus the area accumulated by $E_A-E_0$ up to $\tau$.
The rescaled amplitude therefore falls while $E_A$ lies above $E_0$ and rises while it lies below, and its limit $a_0$ records the total area.
$\mathrm{e}^{E_0\tau}Z(\tau)$ decays monotonically to $z_0$, so $E_Z$ covers an area of $-\ln z_0$, which the inset of (a) shows growing with the coupling.
$\mathrm{e}^{E_0\tau}P(\tau)$ and $\mathrm{e}^{E_0\tau}P_\text{FEP}(\tau)$ start at one and fall, and they can return to one only by rising, that is, with their estimators below $E_0$.
In this form, an amplitude that has not yet returned to one shows directly that the dip is not complete.
A return of $E_P$ or $E_{P_\text{FEP}}$ to $E_0$ can therefore only be observed if the average sign stays resolvable until the dip is complete.
We show in~\cref{subsec:challenges} that this is not the case for the strongly coupled hole polaron in \ce{LiF}.

\subsection{Challenges in the strong coupling regime} \label{subsec:challenges}
\begin{figure}
    \centering
    \includegraphics[width=\linewidth]{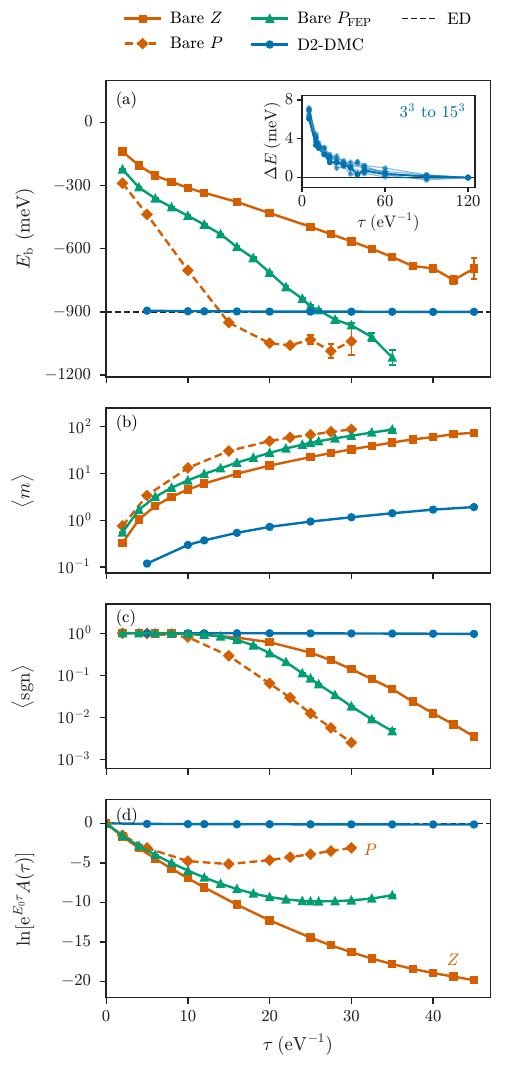}
    \caption{
    Hole polaron in \ce{LiF} on a $3^3$ $\mathbf{k}$-mesh, sampled in bare frame, via $Z$, $P$, and $P_\text{FEP}$ amplitudes, and D2 frame.
    (a) Polaron binding energy vs projection time $\tau$. The dashed line is the extrapolated ED reference at $-900.2$~meV (\cref{sec:validation_sm}). Points with $\langle \operatorname{sgn}\rangle < 2\times10^{-3}$ are omitted from all panels. Inset: $E_Z(\tau) - E_Z(120~\mathrm{eV}^{-1})$ via D2-DMC on odd meshes ranging from $3^3$ to $15^3$.
    (b) Sign-weighted mean sampled order $\langle m\rangle$.
    (c) Average sign $\langle \operatorname{sgn}\rangle$.
    (d) Logarithm of the rescaled amplitudes $\mathrm{e}^{E_0\tau}A(\tau)$ from integration via trapezoidal rule. The dashed line marks $\ln a_0=0$, which the $P$ and $P_\text{FEP}$ graphs have to return to.
    }
    \label{fig:fig2}
\end{figure}
\cref{fig:fig2} compares estimators in the bare frame with D2-DMC
for the hole polaron in \ce{LiF} on a $3^3$ $\mathbf{k}$-mesh, which is in the strong coupling regime. 
At this mesh size, an ED reference is in reach (see~\cref{sec:validation_sm}), and we can directly validate the binding energy. 
The bare frame expansion is sampled as the diagonal amplitude $Z$, the connected amplitude $P$, and the FEP-DMC amplitude $P_\text{FEP}$. 
The D2-DMC runs, shown in blue, sample the diagonal amplitude of the D2 reference in the displaced frame (\cref{subsec:d2dmc}).

\Cref{fig:fig2}(a) shows the binding energies from the three bare-frame estimators.
$E_Z$ approaches the ED value from above, as it must for a diagonal amplitude, but it is still far from converged at the largest sampled $\tau$.
On the other hand, the connected estimator $E_P$ is not monotonic in $\tau$.
$E_P$ passes below $E_0$ around $\tau\approx14~\mathrm{eV}^{-1}$ and 
stays about $0.15~\mathrm{eV}$ below the ED value up to the largest possible projection times at which the sign stays resolvable. Over this window it appears like a converged plateau.

The estimator of the FEP-DMC ensemble behaves similarly.
Since $E_{P_\text{FEP}}$ starts at the same value as $E_P$, $E_{P_\text{FEP}}$ also has to pass below $E_0$, which it does at $\tau\approx26~\mathrm{eV}^{-1}$.
The D2-DMC estimator instead starts at the D2 energy, only $\approx 20~\mathrm{meV}$ from $E_0$, and converges from above to the ED value, as it must for a diagonal amplitude.
The inset shows its remaining approach on a finer scale.
For all meshes from $3^3$ to $15^3$, it approaches its value at $\tau=120~\mathrm{eV}^{-1}$ within a few meV throughout the projection.

\Cref{fig:fig2}(b,c) shows why the estimators in the bare frame cannot be followed to convergence.
For the bare-frame $Z$, the sampled mean diagram order 
\begin{align}
    \langle m\rangle \equiv \frac{\sum_\mathcal{C} m(\mathcal{C}) \: W(\mathcal{C})}{\sum_\mathcal{C} W(\mathcal{C})}, 
\end{align}
with $m(\mathcal{C})$ the diagram order of configuration $\mathcal{C}$,
grows by two orders of magnitude as projection time is increased up to $45~\mathrm{eV}^{-1}$. 
The average sign
\begin{align}
    \langle \operatorname{sgn}\rangle \equiv \frac{\sum_\mathcal{C} W(\mathcal{C})}{\sum_\mathcal{C} |W(\mathcal{C})|},
\end{align}
decays correspondingly from $1$ to $3.5\times10^{-3}$, while none of the estimators in the bare frame have converged.
By the time $E_{P_\text{FEP}}$ passes $E_0$, the average sign 
has fallen to $0.06$.
The number of samples for a fixed error bar grows as $1/\langle\mathrm{sgn}\rangle^2$.~\cite{troyer_computational_2005,loh_sign_1990}
Energies at $\tau=45~\mathrm{eV}^{-1}$ already cost $8\times10^{4}$ times as much as a sign-free run, while the sign keeps decaying exponentially and energy is far from convergence. 
For this system, estimators in the bare frame hence do not converge within accessible projection times.
In the displaced frame, the mean order stays below two, and the sign stays close to one. At $\tau=45~\mathrm{eV}^{-1}$, the order is $1.9$ instead of $74$, and the sign is $0.97$ instead of $3.5\times10^{-3}$.

\begin{figure*}[!t]
    \centering
    \includegraphics[width=\linewidth]{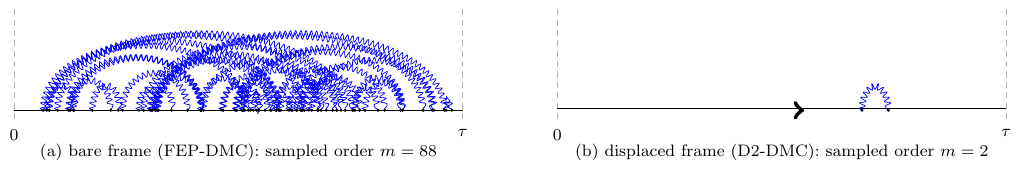}
    \caption{Sampled configurations for the hole polaron in \ce{LiF} on a $3^3$ $\mathbf{k}$-mesh at $\tau=45~\mathrm{eV}^{-1}$. Diagrams of order $m$ are drawn, close to the raw (not sign-weighted) mean order of each run. (a) Bare frame at $m=88$, with a raw mean order of $96$ and $\langle m\rangle=74$. (b) Displaced frame at $m=2$, with a raw mean order of $2.2$ and $\langle m\rangle=1.9$. Blue arcs correspond to phonon propagators, while horizontal lines are carrier propagators. The double line in (b) represents the lattice-dressed propagator of D2-DMC.}
    \label{fig:diagrams}
\end{figure*}

\begin{figure*}[!t]
    \centering
    \includegraphics[width=\linewidth]{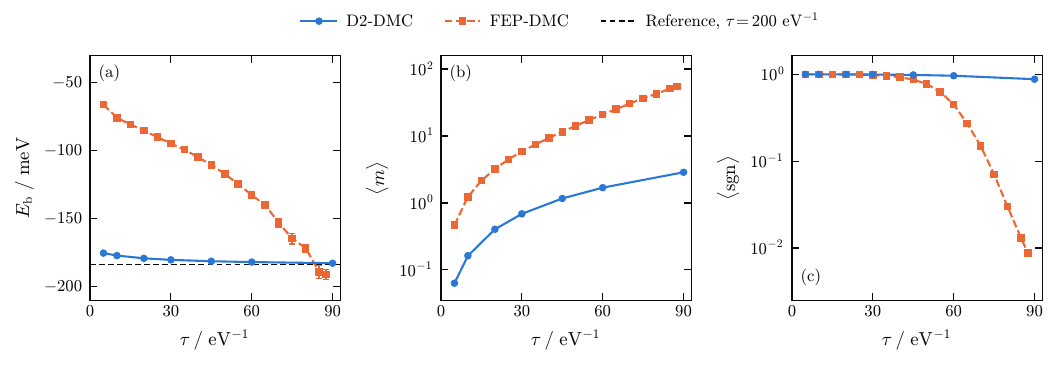}
    \caption{Hole polaron in \ce{NaCl} on a $3^3$ $\mathbf{k}$-mesh via FEP-DMC and D2-DMC. 
    (a) Polaron binding energy versus projection time $\tau$. The dashed line is the reference binding energy, obtained from D2-DMC at $\tau=200~\mathrm{eV}^{-1}$. 
    (b) Sign-weighted mean diagram order $\langle m \rangle$ and
    (c) average sign $\langle \operatorname{sgn} \rangle$ versus $\tau$.}
    \label{fig:nacl_dmc}
\end{figure*}
\Cref{fig:fig2}(d) shows $\ln(\exp(E_0\tau) A(\tau))$ for $A=P$, $A=Z$, and $A=P_\text{FEP}$ versus $\tau$ in the bare frame, and similarly $A=Z$ in the D2 frame. These curves are obtained by integrating the estimators of \cref{fig:fig2}(a) from $E_A(0)=\varepsilon_{\mathrm{VBM}}$. 
By \cref{eq:area_zero}, the curves for $P$ and $P_\text{FEP}$ have to return to zero, which requires their estimators to climb back to $E_0$ from below.
Approximately integrating positive and negative lobes of $E_P-E_0$ via the trapezoidal rule shows that the estimator has to remain below $E_0$ for another $20~\mathrm{eV}^{-1}$. This means convergence can be expected at the earliest at $\tau=50~\mathrm{eV}^{-1}$. 
This projection time is out of reach due to the severity of the sign problem for the hole polaron in \ce{LiF}. 
The curve for $Z$ instead has to approach $\ln z_0$, since by \cref{eq:area_z} the area $E_Z$ has to cover on its descent to $E_0$ is $-\ln z_0$.
At the final sampled $\tau$ we find $\ln(\exp(\tau E_0) Z(\tau))$ to be at around $-20$, so the ground state weight $z_0$ of the free reference state is $<10^{-8}$.
The D2-DMC curve instead stays close to zero throughout, so the D2 reference has nearly all of its weight on the lowest polaron states.
For a finite $\mathbf{k}$-mesh there are $N_\mathbf{k}$ such states, corresponding to a flat polaron band in crystal momentum. The tunnelling splitting between these states is far below the resolution provided by $1/\tau$. The D2 reference has equal weight on each of these states, and the estimator converges to their energy, which is $E_0$ up to the energy level splitting between these states.  

The 
undershoot is thus a property of the amplitude sampled. The sum rule provides a convergence check. The total area is at most $\ln N_b$. An estimator descending with an area larger than that cannot be converged without ascending first. For the hole polaron in \ce{LiF}, this convergence test demands that the estimator shown in Supplementary Fig.~S3 of Ref.~\onlinecite{luo_first-principles_2025} must rise again. The other panels in the same figure approach their converged formation energy from below, meaning they have completed the undershoot properly.
The free carrier 
has a ground-state weight below $10^{-8}$, and projecting it out takes longer than the sign survives. 
The D2 reference removes both problems at once. Most of its weight lies on the lowest polaron states, so there is little area to cover, and the sign survives the whole projection.

\Cref{fig:diagrams} shows why the displaced frame needs so few diagrams. It compares sampled configurations from the two frames for the same $3^3$ $\mathbf{k}$-mesh.
In the bare frame, a typical diagram contains many phonon lines, which together rebuild the coherent lattice displacement.
In the displaced frame, the dressed carrier propagators already carry this displacement, and a few phonon lines suffice.
This is the origin of the low order and the healthy sign in \cref{fig:fig2}(b,c).

A more direct comparison of average sign and diagram order for strongly coupled hole polarons in \ce{LiF} and \ce{NaCl} and the electron polaron in \ce{LiF} in the intermediate coupling regime is provided in~\cref{tab:d2dmc_vs_fepdmc}.
We note that the FEP-DMC sign and diagram order still appear to be well-behaved for the hole polaron in \ce{NaCl} at $\tau=30~\mathrm{eV}^{-1}$.
This is a result of the binding energy being about five times smaller than that of the hole polaron in \ce{LiF} on this $\mathbf{k}$-mesh, which keeps the diagram order low at a given $\tau$. The projection itself is slower, since the phonon frequencies of \ce{NaCl} are about $2.5\times$ smaller than those of \ce{LiF}. 
Correspondingly, at $\tau=30~\mathrm{eV}^{-1}$ the estimator $E_{P_\text{FEP}}$ is $89~\mathrm{meV}$ above the converged D2-DMC value. That means the projection is far from converged at $\tau=30~\mathrm{eV}^{-1}$, as it has not passed through the necessary undershoot yet.

This can be seen directly from~\cref{fig:nacl_dmc}(a). The FEP-DMC binding energy undershoots the D2-DMC reference energy only at $\tau=85~\mathrm{eV}^{-1}$. 
At the same imaginary time, the mean diagram order $\langle m \rangle$ has reached 50, and the average sign has decayed to about $10^{-2}$. 
We cannot resolve the full undershoot of the estimator required by the sum rule. As for the hole polaron in \ce{LiF}, this is due to the sign, which is rapidly decaying by the time (see~\cref{fig:nacl_dmc}(c)), making it unfeasible to access later projection times than $\tau=90~\mathrm{eV}^{-1}$.
Hence, similar to the hole polaron in \ce{LiF}, the sign problem prevents us from converging the ground state energy in accessible projection times for the small hole polaron in \ce{NaCl}.

\begin{table}[t]
    \centering
    \caption{Mean sampled diagram order $\langle m \rangle$ and average sign $\langle \mathrm{sgn}\rangle$ for FEP-DMC and D2-DMC, on a $3^3$ $\mathbf{k}$-mesh, at $\tau=30~\mathrm{eV}^{-1}$. 
    }
    \label{tab:d2dmc_vs_fepdmc}
    \begin{tabular*}{\columnwidth}{@{\extracolsep{\fill}}lcccc@{}}
        \hline \hline
        & \multicolumn{2}{c}{FEP-DMC}
        & \multicolumn{2}{c}{D2-DMC} \\
        System  %
        & $\langle m \rangle$
        & $\langle \mathrm{sgn} \rangle$
        & $\langle m \rangle$
        & $\langle \mathrm{sgn} \rangle$ \\
        \hline
        \ce{LiF} (h) & 64.0(5) & 0.0182(5) & 1.16 & 0.988 \\
        \ce{NaCl} (h) & 5.86(1) & 0.981 & 0.685(1) & 0.996 \\
        \ce{LiF} (e) & 2.22(3) & 0.999 & 2.12(1) & 0.999 \\ [0.5ex]
        \hline \hline
    \end{tabular*}
\end{table}

\subsection{Ab-initio results in the thermodynamic limit} \label{sec:abinitio}
\begin{table}[t]
    \centering
    \caption{Polaron binding energies (eV) via D2, CSPT2, and D2-DMC, extrapolated to the thermodynamic limit by Makov--Payne extrapolation.~\cite{makov_periodic_1995} The D2-DMC uncertainty arises from the extrapolation uncertainty. We compare against published FEP-DMC values from Ref.~\onlinecite{luo_first-principles_2025} where available.} 
    \label{tab:results}
    \begin{tabular*}{\columnwidth}{@{\extracolsep{\fill}}lcccc@{}}
        \hline \hline
        System  %
        & D2
        & CSPT2
        & D2-DMC 
        & FEP-DMC\\
        \hline
        \ce{LiF} (h) & $-1.920$ & $-1.936$ & $-1.94(1)$ & $-2.26$  \\
        \ce{NaCl} (h) & $-0.593$ & $-0.604$ & $-0.61(1)$ & ---\\
        \ce{LiF} (e) & $-0.239$ & $-0.363$  & $-0.39(2)$ & $-0.408$ \\ [0.5ex]
        \hline \hline
    \end{tabular*}
\end{table}
\begin{figure}[!t]
    \centering
    \includegraphics[width=\linewidth]{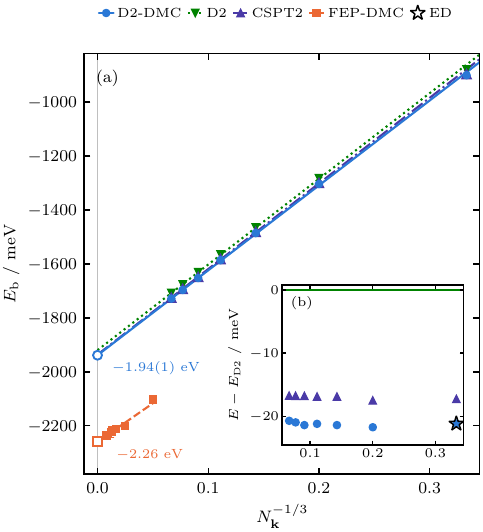}
    \caption{(a) Binding energy of the \ce{LiF} hole polaron versus $N_\mathbf{k}^{-1/3}$. Makov--Payne extrapolation~\cite{makov_periodic_1995} yields a D2-DMC binding energy of $-1.94(1)~\mathrm{eV}$ at $\tau = 120~\mathrm{eV}^{-1}$. D2-DMC error bars are $\sim 0.2~\mathrm{meV}$ and not visible on the scale of the plot. Open symbols mark the TDL extrapolated binding energy. FEP-DMC data is published in Ref.~\onlinecite{luo_first-principles_2025}. (b) Correlation energy beyond the D2 reference on the same x-axis as panel (a).}
    \label{fig:binding_energy_size_extrap}
\end{figure}
The $3^3$ $\mathbf{k}$-mesh of \cref{subsec:challenges} allowed a direct comparison with ED, but it is far from the thermodynamic limit (TDL).
Since D2-DMC keeps a healthy sign on larger meshes, we can now follow the binding energy on larger meshes and extrapolate.
We do this for the three systems of \cref{tab:d2dmc_vs_fepdmc}, the hole polarons in \ce{LiF} and \ce{NaCl} and the electron polaron in \ce{LiF}. 
We use a free-carrier reference for D2-DMC calculations for the electron polaron in \ce{LiF}.
Without an ED reference at these sizes, we compare with the variational D2 energy, with second-order coherent state perturbation theory (CSPT2),~\cite{lee_constrained-path_2021} and with published FEP-DMC values.
More details on CSPT2 are provided in Refs.~\onlinecite{robinson_ab_2025,baumgarten_scalable_2026}. Its relation to the perturbative expansion in the displaced frame is derived in~\cref{subsec:cspt2}.

\cref{tab:results} collects the polaron binding energies extrapolated to the TDL, comparing D2, CSPT2, and D2-DMC with published FEP-DMC values.
For the hole polaron in \ce{LiF} the finite-size ladder is shown in~\cref{fig:binding_energy_size_extrap}. 
At $\tau=120~\mathrm{eV}^{-1}$, D2-DMC reaches error bars of $0.2~\mathrm{meV}$ at every sampled $\mathbf{k}$-mesh with an average sign of $0.42 - 0.62$. 
Even at the moderate $\mathbf{k}$-meshes accessible to D2-DMC for this system, the polaron is already in the linear regime. Linear extrapolation yields a binding energy of $-1.94(1)~\mathrm{eV}$ in the TDL. 
This binding energy is $\approx 0.32 \:\mathrm{eV}$ above the published FEP-DMC result and consistent with the previously obtained variational results. 
Finite-size extrapolation for the \ce{NaCl} hole and \ce{LiF} electron polarons is discussed in~\cref{sec:abinitio_sm}. 

The \ce{NaCl} hole polaron is another strongly coupled system, where D2-DMC yields a roughly constant energy lowering by $16 \:\mathrm{meV}$ across all $\mathbf{k}$-meshes. 
Its TDL binding energy is $-0.61(1)~\mathrm{eV}$ at $\tau=200~\mathrm{eV}^{-1}$, where the sign is $\sim0.3$ and energies are converged to about $1~\mathrm{meV}$.

Lastly, the \ce{LiF} electron polaron is a large polaron in the intermediate coupling regime, for which the momentum projection is necessary for a quick convergence in $\tau$. We therefore use the undisplaced vacuum with a Bloch state at the conduction band minimum as a reference, hence conserving crystal momentum and reducing D2-DMC to conventional DMC, sampling a diagonal amplitude. 
The expansion remains well conditioned and the TDL binding energy of $-0.39(2)~\mathrm{eV}$ agrees well with the published FEP-DMC value of $-0.408~\mathrm{eV}$. We did not go up to the mesh sizes of Refs.~\onlinecite{luo_first-principles_2025,baumgarten_scalable_2026}, and the remaining discrepancies to their published TDL values can be traced to the smaller $\mathbf{k}$-meshes (up to $21^3$) used in our extrapolation. 

\section{Conclusions} \label{sec:conclusions}
In this work, we investigated the projection amplitude sampled in FEP-DMC and extended the method to strongly coupled polarons.
The connected amplitude of Mishchenko {\it et al.}~\cite{mishchenko_diagrammatic_2000} and the reduced FEP-DMC ensemble are not diagonal amplitudes, so their energy estimators are not variational.
We derived an area sum rule showing that these estimators must pass below the exact ground-state energy before they can converge, given that the number of electronic bands is not greater than the degeneracy of the ground state.
For the hole polaron in \ce{LiF}, this undershoot coincides with the collapse of the average sign in the bare expansion, whose diagram order grows rapidly with projection time.
Hence, none of the estimators in the bare frame converge to the ground state in projection times accessible to us. To establish this, we use a convergence test offered by a sum rule we introduce.

To overcome this, we introduced D2-DMC, which displaces the phonon vacuum around an optimized D2 reference and moves the classical lattice distortion into the carrier propagator.
The remaining expansion requires far fewer, lower-order diagrams, and the average sign stays healthy across the whole projection.
Since D2-DMC samples a diagonal amplitude, its estimator remains bounded by the ground-state energy.
It reproduces exact diagonalization on small meshes and yields thermodynamic-limit binding energies for the hole polarons in \ce{LiF} and \ce{NaCl} that are consistent with variational and coherent-state perturbative results.

However, using the D2 reference breaks translational symmetry and comes at a price.
Without crystal-momentum projection, convergence is set by small energy gaps across momentum sectors, making D2-DMC inefficient for weakly coupled polarons on dense meshes.
An accurate method that is efficient across all coupling regimes therefore remains to be developed.
Translationally invariant approaches such as delocalized coupled-cluster theory~\cite{wu_delocalized_2026} and auxiliary-field quantum Monte Carlo for coupled electrons and phonons~\cite{lee_constrained-path_2021} offer promising routes toward this goal.
Our work highlights the importance of considering the properties of the sampled amplitudes in designing unbiased projector methods and producing benchmark-quality polaron properties.

\section{Acknowledgements}
We thank David Reichman, Feliciano Giustino, and Marco Bernardi for helpful discussions and the anonymous referees of Ref.~\onlinecite{baumgarten_scalable_2026}, whose comments motivated this work.
This work is supported by the U.S. Department of Energy, Office of Science, under Award Number DE-SC0021013 titled ‘Emergent Phenomena in Quantum Dynamics: From Chaos to Spacetime’.
We used computational resources from FASRC supported by the FAS Division of Science Research Computing Group at Harvard, and the Anvil system at Purdue University through allocation CHE250068 from the Advanced Cyberinfrastructure Coordination Ecosystem: Services \& Support (ACCESS) program, supported by National Science Foundation grants \#2138259, \#2138286, \#2138307, \#2137603, and \#2138296.

\section{Data Availability}\label{sec:data}
Source data and code used to produce results presented in this work will be released upon publication.

\section{AI statement}
We used Claude Opus 5, Fable 5, Fable 5.1, and Fable 5.2 to aid D2-DMC implementation and manuscript preparation. The authors supervised and verified all uses.

\bibliography{references}

\clearpage
\onecolumngrid

\appendix
\setcounter{secnumdepth}{2}

\renewcommand{\thesection}{\Alph{section}}
\crefalias{section}{appendix}
\crefalias{subsection}{subappendix}

\makeatletter
\@addtoreset{equation}{section}
\@addtoreset{figure}{section}
\@addtoreset{table}{section}
\makeatother

\renewcommand{\theequation}{\Alph{section}\arabic{equation}}
\renewcommand{\thefigure}{\Alph{section}\arabic{figure}}
\renewcommand{\thetable}{\Alph{section}\arabic{table}}

\section{Projection amplitudes and energy estimators} \label{sec:estimators_sm}
\subsection{Direct estimator} \label{subsec:direct_estimator}
We evaluate \cref{eq:log_deriv_A} via the direct estimator introduced by Mishchenko {\it et al.},~\cite{mishchenko_diagrammatic_2000} 
where each diagram is assigned an energy.
Differentiating $\ln Z$ directly yields
\begin{align} \label{eq:direct_estimator}
    E_Z(\tau) = \left\langle \frac{1}{\tau}\left[\sum_{j=0}^{2p}\Delta\tau_j\,\langle\hat{h}\rangle_j + \sum_{l=1}^{p}\omega_{\nu_l\mathbf{q}_l}\left(\tau_{b_l}-\tau_{a_l}\right) - 2p\right]\right\rangle_W ,
\end{align}
where $\Delta\tau_j=\tau_{j+1}-\tau_j$ is the imaginary time difference separating vertices $j$ and $j+1$ (with $\tau_0=0$ and $\tau_{2p+1}=\tau$), $\langle\cdot\rangle_W$ denotes the average over the sampled diagrams with weight $W$, and
\begin{align} \label{eq:segment_energy}
    \langle\hat{h}\rangle_j = \frac{\operatorname{Tr}_\mathcal{B}\left[\cdots\,\varepsilon_{\mathbf{k}_j}\,\mathrm{e}^{-\Delta\tau_j\varepsilon_{\mathbf{k}_j}}\cdots\right]}{\operatorname{Tr}_\mathcal{B}\left[\cdots\,\mathrm{e}^{-\Delta\tau_j\varepsilon_{\mathbf{k}_j}}\cdots\right]}
\end{align}
is the carrier energy on segment $j$ (with $\mathbf{k}_{2p}=\mathbf{k}_0$). 

The same expression holds for amplitudes with external phonons.
A diagram with $p$ internal arcs and $N$ external phonons has $m=2p+2N$ vertices, so that $2p$ is replaced by $m$ and the first sum runs over the $m+1$ carrier segments.
An external phonon $i$ that is absorbed at $\tau_{a_i}$ and emitted at $\tau_{e_i}$ adds $\omega_{\mathbf{q}_i}\left(\tau_{a_i}+\tau-\tau_{e_i}\right)$ to the phonon term, which is its frequency times the total length of its two lines.

\subsection{Diagonal amplitudes and the connected amplitude} \label{subsec:fixed_endpoint_est}
As in \cref{subsec:estimators}, we suppress band and phonon-mode indices in the remainder of this appendix.
For a normalized reference $|\phi_0\rangle$, a diagonal amplitude decomposes as
\begin{equation} \label{eq:proj_amplitude}
    \langle\phi_0|\mathrm{e}^{-\tau\hat{H}}|\phi_0\rangle = \sum_n \left|\langle\Psi_n|\phi_0\rangle\right|^2\,\mathrm{e}^{-E_n\tau},
\end{equation}
and its estimator, \cref{eq:EZ_spectral}, is the mean $\langle\hat{H}\rangle_\tau$ of the eigenvalues in the normalized distribution $w_n(\tau)\propto|\langle\Psi_n|\phi_0\rangle|^2\,\mathrm{e}^{-E_n\tau}$.
Its slope is minus the variance in the same distribution,
\begin{align}
    \partial_\tau\langle\hat{H}\rangle_\tau = -\left(\langle\hat{H}^2\rangle_\tau-\langle\hat{H}\rangle_\tau^2\right)\leq0,
\end{align}
so the estimator decreases monotonically to $E_0$.
This holds for $Z$, for every $Z_N$, and for sums of such amplitudes with positive coefficients, in particular $Z_\mathrm{full}$.
All boundary states are normalized.

The connected amplitude however is not of this form.
Sorting the diagrams of $Z_N$ by the set $T\subseteq\{1,\ldots,N\}$ of external phonons that are spectators expresses $Z_N$ through the spectator-free parts of the lower sectors. Inverting this relation gives
\begin{align} \label{eq:gf_inv}
    \bar{Z}_N(\mathbf{k},\tau;\{\mathbf{q}\}) = \sum_{T}(-1)^{|T|}\,\prod_{j\in T}\mathrm{e}^{-\omega_{\mathbf{q}_j}\tau}\; Z_{N-|T|}\Big(\mathbf{k}-\sum_{j\in T}\mathbf{q}_j,\tau;\{\mathbf{q}_j\}_{j\notin T}\Big),
\end{align}
with $Z_0\equiv Z$. A spectator removes its momentum from the total crystal momentum and leaves the carrier momentum unchanged.
For $N=1$, \cref{eq:gf_inv} reduces to \cref{eq:Z1_decomp}.

Three properties used in the main text follow from \cref{eq:gf_inv}.
First, every term is a positive factor times a diagonal amplitude of the form of \cref{eq:proj_amplitude}, and carries the sign $(-1)^{|T|}$. $P$ (\cref{eq:P_def}) is therefore a sum of exponentials with coefficients of both signs, and neither the bound nor the monotonicity derived above applies to $E_P$.
Second, at the ground-state momentum every term with $T\neq\emptyset$ decays at least as $\mathrm{e}^{-(E_0+\omega_{\min})\tau}$, where $\omega_{\min}$ is the lowest phonon frequency. The coefficient of $\mathrm{e}^{-E_0\tau}$ in $P$ is therefore the one of $Z_\mathrm{full}$, the sum of the ground-state weights of all boundary states, which equals one for a non-degenerate ground state.
Third, at $\tau=0$ every factor on the right-hand side of \cref{eq:gf_inv} equals one, the amplitudes being norms of boundary states. For $N\geq1$ this leaves
\begin{align} \label{eq:Zbar_zero}
    \bar{Z}_N(\mathbf{k},0;\{\mathbf{q}\}) = \sum_T(-1)^{|T|} = (1-1)^N = 0 .
\end{align}
In terms of diagrams, every diagram of $\bar{Z}_N$ has at least $2N$ vertices and is therefore $\mathcal{O}(\tau^{2N})$. Hence $P(\mathbf{k},0)=Z(\mathbf{k},0)=1$ and $E_P(0)=E_Z(0)=\varepsilon_{\mathbf{k}}$.
We also use \cref{eq:gf_inv} to evaluate $P$ from the ED amplitudes in \cref{sec:model_sm}.

\section{Displaced-frame expansion} \label{sec:digrammatics_sm}
This appendix provides the Hamiltonian in the displaced frame, the D2 reference, and the diagram weight sampled by D2-DMC (\cref{subsec:d2dmc}).

\subsection{Transformed Hamiltonian} \label{subsec:displaced_ham}
After applying \cref{eq:phonon_displacement} to \cref{eq:hamiltonian} we can repartition $\tilde{H}=\tilde{H}_0+\tilde{V}$ and define
\begin{align}
\begin{split} \label{eq:full_ham}
    \tilde{H} &= \underbrace{\underbrace{\sum_{n\mathbf{k}} \varepsilon_{n\mathbf{k}} c_{n\mathbf{k}}^\dagger c_{n\mathbf{k}} + \frac{1}{\sqrt{N_\mathbf{k}}}\sum_{\mathbf{k}\mathbf{q}mn\nu} g_{mn}^\nu(\mathbf{k},\mathbf{q} ) c_{m\mathbf{k}+\mathbf{q}}^\dagger c_{n\mathbf{k}} \left(B_{\nu\mathbf{q}} + B_{\nu-\mathbf{q}}^*\right)}_{\equiv \tilde{h}} + \sum_{\nu\mathbf{q}} \omega_{\nu\mathbf{q}} |B_{\nu\mathbf{q}}|^2 + \sum_{\nu\mathbf{q}}\omega_{\nu\mathbf{q}}b_{\nu\mathbf{q}}^\dagger b_{\nu\mathbf{q}}}_{\equiv\tilde{H}_0} \\
    &\qquad+ \underbrace{\frac{1}{\sqrt{N_\mathbf{k}}}\sum_{\mathbf{k}\mathbf{q}mn\nu} g_{mn}^\nu(\mathbf{k},\mathbf{q} ) c_{m\mathbf{k}+\mathbf{q}}^\dagger c_{n\mathbf{k}} \left(b_{\nu\mathbf{q}} + b_{\nu-\mathbf{q}}^\dagger\right)  + \sum_{\nu\mathbf{q}}\omega_{\nu\mathbf{q}} \left( B_{\nu\mathbf{q}} b_{\nu\mathbf{q}}^\dagger + B_{\nu\mathbf{q}}^* b_{\nu\mathbf{q}} \right)}_{\equiv\tilde{V}}.
\end{split}
\end{align}
The last term of $\tilde{V}$ is linear in $b^\dagger_{\nu\mathbf{q}}$ and $b_{\nu\mathbf{q}}$. These types of diagrams are commonly referred to as tadpoles, and leave the dressed carrier state unchanged. It is easy to see that crystal momentum cannot be conserved for diagrams in this expansion.

\subsection{D2 reference}
A D2 state is a product of a carrier state and a phonon state. The carrier state is parametrized by amplitudes $A_{n\mathbf{k}}$, the phonon state by coherent displacements $B_{\nu\mathbf{q}}$, and is spelled out in \cref{eq:d2_reference}.
In practice variational parameters $A_{n\mathbf{k}}$ and $B_{\nu\mathbf{q}}$ may be obtained from a joint optimization. 
The stationarity condition for the coherent displacements reads
\begin{align}\label{eq:d2_stationarity}    
-B_{\nu\mathbf{q}}^*= \frac{\frac{1}{\sqrt{N_\mathbf{k}}}\sum_{mn\mathbf{k}}g_{mn}^\nu(\mathbf{k},\mathbf{q}) A_{m\mathbf{k}+\mathbf{q}}^* A_{n\mathbf{k}}}{\omega_{\nu\mathbf{q}}}.
\end{align}
This analytical relation between $B_{\nu\mathbf{q}}$ and $A_{n\mathbf{k}}$ allows the optimization to be carried out exclusively on the carrier amplitude space. 
The D2 energy functional is given by
\begin{align}
    E_\text{D2} = \langle \Phi_\text{D2} | \hat{H} |\Phi_\text{D2}\rangle = \langle\alpha_0|\tilde{H}|\alpha_0\rangle = \langle\alpha_0|\tilde{h}|\alpha_0\rangle + \sum_{\nu\mathbf{q}} \omega_{\nu\mathbf{q}} |B_{\nu\mathbf{q}}|^2.
\end{align}
We can see that this is minimized by the lowest eigenvector of the dressed carrier Hamiltonian $\tilde{h}$, $|\alpha_0\rangle=\sum_{n\mathbf{k}}A_{n\mathbf{k}}c_{n\mathbf{k}}^\dagger|0\rangle$.

When setting $B_{\nu\mathbf{q}}=0$, the repartitioning of the Hamiltonian becomes undone, as the displacement operator $\mathcal{D}(B)$ acting on the Hamiltonian is just the identity. In this case, the displaced-frame expansion is identical to the bare-frame expansion. The corresponding carrier amplitudes minimizing the resulting energy functional just correspond to populating the VBM or CBM, i.e. a free-carrier reference. This also restores crystal-momentum conservation per diagram.

\subsection{Vertex and diagram weights} \label{subsec:d2_weight}
We can simplify the displaced-frame perturbation for the case of optimal coherent displacements $B_{\nu\mathbf{q}}$. Inserting \cref{eq:d2_stationarity} into the last term of \cref{eq:full_ham}, we find
\begin{align}
    \tilde{V} = \frac{1}{\sqrt{N_\mathbf{k}}} \sum_{\nu\mathbf{q}} \underbrace{\sum_{\mathbf{k}mn} g_{mn\nu}(\mathbf{k},\mathbf{q}) \left( c_{m\mathbf{k}+\mathbf{q}}^\dagger c_{n\mathbf{k}} - A_{m\mathbf{k}+\mathbf{q}}^* A_{n\mathbf{k}}\right)}_{\equiv X_{\nu\mathbf{q}}} \left(b_{\nu\mathbf{q}}+ b_{\nu -\mathbf{q}}^\dagger \right).
\end{align}
This is the displaced-frame vertex, and per construction
\begin{equation}
    \langle \alpha_0|X_{\nu\mathbf{q}}|\alpha_0\rangle = 0,
\end{equation}
which means the carrier has to change state when hit by the perturbation if it was previously in the D2 carrier state.

With the vertex on hand, we can now write the expression for the diagram weights used in the D2-DMC algorithm. For this we first need to diagonalize $\tilde{h}$ to obtain the full set of $N_\mathbf{k}N_b$ dressed orbitals. We denote by $|\alpha\rangle$ the product of a dressed orbital and the phonon vacuum of the displaced frame. These are the eigenstates of $\tilde{H}_0$ without phonons,
\begin{equation}
    \tilde{H}_0|\alpha\rangle = \tilde{E}_\alpha|\alpha\rangle.
\end{equation}
The D2 state is $|\Phi_\text{D2}\rangle=\hat{\mathcal{D}}(B)|\alpha_0\rangle$, with $E_\text{D2}=\tilde{E}_{\alpha_0}$.
We can then write the propagator in the dressed basis as
\begin{equation}
    U(\Delta\tau) = \sum_\alpha |\alpha\rangle \:\mathrm{e}^{-\Delta\tau \tilde{E}_\alpha} \: \langle \alpha|.
\end{equation}
The relevant amplitude in our implementation is 
\begin{align}
    Z(\tau) = \langle \Phi_\text{D2} |\mathrm{e}^{-\tau\hat{H}}|\Phi_\text{D2}\rangle = \langle\alpha_0|\mathrm{e}^{-\tau\tilde{H}}|\alpha_0\rangle.
\end{align}
Putting everything together, the diagram weights can be identified as 
\begin{align}
    W(\mathcal{C}) = \frac{1}{N_\mathbf{k}^p} \left[\prod_{l=1}^p D(\omega_{\nu_l \mathbf{q}_l}, \tau_{b_l} - \tau_{a_l})\right] \langle \alpha_0|U(\tau-\tau_{2p}) X^{(2p)} U(\tau_{2p}-\tau_{2p-1}) \cdots X^{(1)} U(\tau_1)|\alpha_0\rangle.
\end{align}
We note that $X^{(j)}=X_{\nu_l,\pm\mathbf{q}_l}$ for the arc $l$ attached to vertex $j$, with the upper sign at the earlier end of the arc, so that the sign of the momentum index flips depending on whether the phonon is emitted or absorbed. Compared to the computation of weights in FEP-DMC, where the carrier string is performed as a train of mat-vecs in band space, in D2-DMC the analogous train is performed in the space spanned by the dressed orbitals, scaling with $N_\mathbf{k}$. Hence, evaluating $W(\mathcal{C})$ costs $m(\mathcal{C})$ $\mathcal{O}(N_b^2 N_\mathbf{k}^2)$ operations.

\subsection{Relation to CSPT2} \label{subsec:cspt2}
We can obtain the CSPT2 energy expression directly from the D2-DMC expansion of the $Z(\tau)$ projection amplitude. 
To see this we can truncate the expansion of 
\begin{center}
\begin{tikzpicture}[baseline=-2pt]
\node at (0,0) {$Z(\tau)\;=$};
\draw[eld] (0.9,0) -- (2.7,0);
\node at (3.1,0) {$+$};
\draw[eld] (3.5,0) -- (7.1,0);
\draw[ph] (6.2,0) arc (0:180:0.85);
\vtx{(4.5,0)} \vtx{(6.2,0)}
\node at (4.0,-0.32) {\footnotesize $\alpha_0$};
\node at (5.35,-0.32) {\footnotesize $\alpha\neq\alpha_0$};
\node at (6.7,-0.32) {\footnotesize $\alpha_0$};
\node at (7.5,0) {$+$};
\draw[eld] (7.9,0) -- (11.3,0);
\draw[ph] (9.9,0) arc (0:180:0.7);
\draw[ph] (10.9,0) arc (0:180:0.7);
\vtx{(8.5,0)} \vtx{(9.9,0)} \vtx{(9.5,0)} \vtx{(10.9,0)}
\node at (12.0,0) {$+\;\cdots$};
\end{tikzpicture}
\end{center}
after diagrams of order $m=2$. The resulting expression can be solved analytically:
\begin{align}
    Z(\tau) & = \langle \alpha_0|\mathrm{e}^{-\tau \tilde{H}}|\alpha_0\rangle \\
    & \approx \langle \alpha_0|\mathrm{e}^{-\tau \tilde{H}_0}|\alpha_0\rangle + \langle \alpha_0|\int_{0}^\tau \mathrm{d}\tau_2 \int_{0}^{\tau_2} \mathrm{d}\tau_1 \: \mathrm{e}^{-(\tau-\tau_2) \tilde{H}_0} \tilde{V} \mathrm{e}^{-(\tau_2-\tau_1) \tilde{H}_0} \tilde{V} \mathrm{e}^{-\tau_1 \tilde{H}_0}|\alpha_0\rangle \\
    &= \mathrm{e}^{-\tau E_\text{D2}} \left[\langle\alpha_0|\alpha_0\rangle + \sum_{\alpha \mathbf{q}\nu} \left|\langle\alpha_0 | \tilde{V}b^\dagger_{\nu\mathbf{q}}|\alpha\rangle\right|^2 \int_0^\tau \mathrm{d}\tau_2 \int_0^{\tau_2}\mathrm{d}\tau_1 \:\:\mathrm{e}^{-(\tau_2-\tau_1)[\tilde{E}_\alpha + \omega_{\mathbf{q}\nu} - E_\text{D2}]}\right] 
\end{align}
After performing the integration and expanding the logarithm to second order before taking the derivative, we end up with
\begin{align}
    E_\text{CSPT2}(\tau) = E_{\mathrm{D}2} - \sum_{\nu\mathbf{q}\alpha}\frac{|\langle\alpha_0|\tilde{V}b^\dagger_{\nu\mathbf{q}}|\alpha\rangle|^2}{\tilde{E}_\alpha + \omega_{\nu\mathbf{q}} - E_\text{D2}}\left( 1- \mathrm{e}^{-\tau (\tilde{E}_\alpha + \omega_{\mathbf{q}\nu}-E_\text{D2})}\right),
\end{align}
where we can see that in the $\tau\to\infty$ limit we recover the CSPT2 energy precisely. 

For the hole polaron in \ce{LiF} on the $3^3$ $\mathbf{k}$-mesh, $E_\mathrm{D2}$ lies $21$~meV above $E_0$, and $E_\text{CSPT2}- E_\text{D2}=-17$~meV recovers most of this difference (\cref{sec:validation_sm}).

\subsection{Mean diagram order} \label{sec:mean-diagram-order}
The mean diagram order $\langle m\rangle$ grows linearly with projection time $\tau$,
\begin{align} \label{eq:order_identity}
    \langle m \rangle = -\tau \langle \hat{V}\rangle + \mathcal{O}(1),
\end{align}
where $\langle\hat{V}\rangle = \braket{\Psi_0|\hat{V}|\Psi_0}$ is the expectation value of the perturbation in the exact ground state $|\Psi_0\rangle$.
To see this, we track the perturbation order via an expansion coefficient $\lambda$, $\hat{H}_\lambda = \hat{H}_0 + \lambda\hat{V}$. All configurations $\mathcal{C}$ of order $m(\mathcal{C})$ then carry a factor $\lambda^m$, so
\begin{align}
        \langle m \rangle \equiv \frac{\sum_\mathcal{C} m(\mathcal{C})\, W(\mathcal{C})}{\sum_\mathcal{C} W(\mathcal{C})} = \lambda\, \partial_\lambda \ln Z_\lambda(\tau) \big|_{\lambda=1},
        \qquad Z_\lambda(\tau) = \braket{\mathrm{ref} | \mathrm{e}^{-\tau \hat{H}_\lambda} | \mathrm{ref}},
\end{align}
For $\tau \to \infty$, 
\begin{equation}
    \ln Z_\lambda = -\tau E_0(\lambda) + \ln|\braket{\mathrm{ref}|\Psi_0(\lambda)}|^2 + \mathcal{O}(\mathrm{e}^{-\tau\Delta}),
\end{equation}
with $\Delta$ the gap above the ground state. Applying $\lambda\partial_\lambda$ at $\lambda=1$ and using the Hellmann--Feynman theorem, $\partial_\lambda E_0 = \braket{\Psi_0|\hat{V}|\Psi_0}$, yields \cref{eq:order_identity}.
The $\mathcal{O}(1)$ term is the $\lambda$-derivative of the overlap and independent of $\tau$. This identity holds for an arbitrary partitioning of $\hat{H}$ into $\hat{H}_0$ and $\hat{V}$, so the frame that minimizes $|\langle\hat{V}\rangle|$ minimizes $\langle m \rangle$.

\section{Sampling in D2-DMC and statistics} \label{sec:sampling}
As stated previously, the configuration space is exactly the same as the configuration space in FEP-DMC. A configuration $\mathcal{C}$ is given by $\mathcal{C} = (p,\pi,\{\nu_l,\mathbf{q}_l\},\{\tau_j\})$. It is comprised of a set of $p$ arcs, each specified by emission and absorption times $\tau_a$ and $\tau_b$ with $\tau_a<\tau_b$.
The walk samples configurations proportional to $|W(\mathcal{C})|$ while recording the phase 
\begin{equation}
    s(\mathcal{C}) = W(\mathcal{C})/|W(\mathcal{C})|,    
\end{equation} 
such that we find for the expectation value of an observable $O$
\begin{align}
    \langle O \rangle_W = \operatorname{Re}\left( \frac{\langle Os\rangle_{|W|}}{\langle s\rangle_{|W|}}\right)
\end{align}
and especially for the expectation value of the sign
\begin{equation}
    \langle \operatorname{sgn}\rangle = \operatorname{Re}(\langle s \rangle_{|W|}).
\end{equation}
Here, $\langle \cdot \rangle_{|W|}$ denotes the average over the sampled configurations. 

\subsection{Updates}
We use the Metropolis--Hastings algorithm.
A proposed configuration $\mathcal{C}'$ is accepted with probability $\min (1,R)$, where
\begin{align}
    R = \frac{|W(\mathcal{C}')|}{|W(\mathcal{C})|} \frac{T(\mathcal{C}'\to \mathcal{C})}{T(\mathcal{C}\to \mathcal{C}')},
\end{align}
and $T(\mathcal{C}\to \mathcal{C}')$ is the probability with which $\mathcal{C}'$ is proposed from $\mathcal{C}$. 

Before introducing the configuration updates for D2-DMC, we want to motivate the distributions we draw internal and external variables from. 
To draw phonon mode $\nu$ and momentum $\mathbf{q}$ of an arc we introduce, following FEP-DMC, the probability density
\begin{align}
    \rho(\nu,\mathbf{q}) \propto \sqrt{\sum_{\alpha \beta} |\langle\alpha|X_{\nu\mathbf{q}}|\beta\rangle|^2} \:+ \:\frac{0.01}{N_\mathbf{k}N_\text{mod}} \sum_{\nu\mathbf{q}} \sqrt{\sum_{\alpha \beta} |\langle\alpha|X_{\nu\mathbf{q}}|\beta\rangle|^2}.
\end{align}
The second term in this density, $1\%$ of the averaged norm of the vertex, is added to sample weakly coupled modes effectively. Otherwise they would be sampled very rarely, but survive correspondingly long, since the arc removal probability is proportional to $\rho(\nu,\mathbf{q})$. 

When adding an arc to a configuration $\mathcal{C}$, one needs to sample the length of the arc, $\Delta$. 
Insertion of a new arc with length $\Delta$ multiplies $|W(\mathcal{C})|$ and changes the carrier matrix train accordingly. While we can only evaluate the carrier train numerically, we can draw exactly from the bosonic propagator contribution, $\mathrm{e}^{-\omega_{\nu\mathbf{q}} \Delta}$. 
Since we only sample diagonal amplitudes, the arc must close within the diagram boundary $(0,\tau)$, restricting the sampled $\Delta \in [0, \tau - \tau_a]$. 
We can thus write the distribution we sample $\Delta$ from, given a phonon arc label, as
\begin{align}
    f(\Delta | \tau-\tau_a, \omega_{\nu\mathbf{q}}) = \frac{\mathrm{e}^{-\omega_{\nu\mathbf{q}} \Delta}}{\int_0^{\tau-\tau_a} \mathrm{d}\Delta \: \mathrm{e}^{-\omega_{\nu\mathbf{q}} \Delta}} = \frac{\omega_{\nu\mathbf{q}}\: \mathrm{e}^{-\omega_{\nu\mathbf{q}} \Delta}}{1 - \mathrm{e}^{-\omega_{\nu\mathbf{q}} (\tau-\tau_a)} }.
\end{align}
This distribution rests on a previous sample of mode and momentum index of the corresponding arc from $\rho(\nu,\mathbf{q})$.  

\begin{enumerate}
    \item {\it Add an arc.} We first sample $\tau_a$ uniformly on $(0,\tau)$ and $(\nu,\mathbf{q})$ from $\rho(\nu,\mathbf{q})$. Once the first insertion time, momentum, and mode are sampled, we can sample the arc's length by drawing from $f$. The full acceptance ratio for the new configuration $\mathcal{C}'$ is then
    \begin{align} \label{eq:R_add}
        R_{\mathrm{add}} = \frac{|W(\mathcal{C}')|}{|W(\mathcal{C})|} \frac{T(\mathcal{C}'\to\mathcal{C})}{T(\mathcal{C}\to\mathcal{C}')},%
    \end{align}
    where $T(\mathcal{C}\to\mathcal{C}')$ is the proposal probability of $\mathcal{C}'$ starting from $\mathcal{C}$. While for the inverse, the removed arc is chosen uniformly from all $p+1$ arcs, we find $T(\mathcal{C}'\to\mathcal{C})=(p+1)^{-1}$. Accumulating all steps in the proposal of the new arc's coordinates, we find $T(\mathcal{C}\to\mathcal{C}')=\tau^{-1} \rho\:f$.
    \item {\it Remove an arc.} As mentioned in the point above, among all $p$ arcs we choose uniformly which one to remove. The corresponding acceptance ratio is the inverse of \cref{eq:R_add}.
    \item {\it Shift the earlier end.} For a uniformly chosen arc, we sample $\tau_a$ uniformly on $(0,\tau_b)$. This update is its own inverse and proposal densities are uniform. Hence, $R = |W(\mathcal{C')}|/|W(\mathcal{C})|$.
    \item {\it Shift the later end.} We sample $\Delta'$ from $f(\Delta'|\tau-\tau_a, \omega_{\nu\mathbf{q}})$. Hence, the total acceptance ratio of the new configuration is $R = \exp(-\omega_{\nu\mathbf{q}}(\Delta - \Delta'))\: |W(\mathcal{C}')|\:/\:|W(\mathcal{C})|$.
    \item {\it Change the label of a uniformly chosen arc.} The acceptance ratio for this move is again simply $R=\left(|W(\mathcal{C}')|/|W(\mathcal{C})|\right) \times \left( \rho(\nu,\mathbf{q}) / \rho(\nu',\mathbf{q}')\right)$.
\end{enumerate}
Since we lose momentum conservation per diagram, a number of updates are eliminated naturally. The carrier propagators are no longer labeled by a well-defined momentum, hence it is straightforward to dispense with topology updates. Note that the full configuration space may be reached just by employing updates of the first and second kind, updates three to five are solely added to reduce autocorrelation time within a chain. 

\section{Holstein model with dispersive phonons and exact diagonalization} \label{sec:model_sm}
\subsection{Model}
The Holstein model with dispersive phonons~\cite{bonca_dynamic_2021} is given by
\begin{align}
    \hat{H} = -2t \sum_{k} \cos k\: c_k^\dagger c_k + \frac{g}{\sqrt{L}} \sum_{kq} c_{k+q}^\dagger c_k\left(b_{-q}^\dagger + b_q\right) + \sum_q \omega_q b_q^\dagger b_q,
\end{align}
where $t$ is the electronic nearest-neighbor hopping amplitude, $g$ is the electron--phonon coupling strength, and the phonon dispersion is given by $\omega_q = \omega_0 + 2 t_\mathrm{ph}\cos q$ with phonon hopping $t_\mathrm{ph}$. 
The results presented in the manuscript were obtained for a $L=4$ site model with $\omega_q = 1 + 0.3\cos q$, $t=1$, $g = 0.1$, $0.5$, $1.5$, periodic boundary conditions, and crystal momentum $k=0$.

\subsection{Basis and exact amplitudes}
At crystal momentum $k$ we can choose a basis on the joint electron--phonon Hilbert space as
\begin{align}
    |\mathbf{n}\rangle_k = c_{k-\sum_q qn_q}^\dagger \prod_q \frac{(b_q^\dagger)^{n_q}}{\sqrt{n_q !}} |0\rangle,
\end{align}
which are also the normalized boundary states of \cref{subsec:fixed_endpoint_est}.
We can diagonalize $\hat{H}$ in this basis, keeping at most 12 phonons distributed over all modes, to directly obtain the diagonal amplitude via its spectral decomposition at any time $\tau$.  
$P$ follows from the same amplitudes via~\cref{eq:gf_inv}.
The FEP-DMC amplitude $P_\text{FEP}$ restricts the order of external phonon lines in imaginary time. This complicates things, since there is no simple identity in terms of $Z$ and $Z_N$ to compute this quantity. Instead, we obtain $P_\text{FEP}$ by doubling the phonon space. That way internal and external phonons live on separate sectors of the Hilbert space. 
For this construction we first realize that for an external phonon in mode $q$, absorbed at $\tau_1$ and emitted at $\tau_2$, the propagator becomes $\mathrm{e}^{-\omega_q \tau} \mathrm{e}^{\omega_q (\tau_2 - \tau_1)}$.
This is the propagator of a boson with energy $-\omega_q$ created at $\tau_1$ and annihilated at $\tau_2$, multiplied by $\mathrm{e}^{-\omega_q \tau}$. 
Hence, the enlargement of the phonon space adds one boson $a_q$ per mode, such that the full Hamiltonian reads
\begin{align}
    \hat{H}_\text{aux} = \hat{H} - \sum_{q}\omega_q a_q^\dagger a_q + \frac{g}{\sqrt{L}}\sum_{kq} c_{k+q}^\dagger c_k \left( \mathrm{e}^{-\tau \omega_q} \:a_q^\dagger + a_{-q}\right).
\end{align}
An external phonon therefore creates an auxiliary boson when it is absorbed, and destroys one when it is re-emitted. In addition, the state carries a flag that is set when the first external phonon is emitted and that forbids the creation of further auxiliary bosons, so that all external phonons are absorbed before any of them is emitted. This construction eliminated the notion of external lines, and we verified a variant of it, which also contains the diagrams of class (iii) in \cref{fig:diagram_external}, by reproducing exact results for $P$, originally obtained from \cref{eq:gf_inv}.

In practice, that means we just propagate a bare carrier reference under $\mathrm{e}^{-\tau \hat{H}_\text{aux}}$, as external phonons now live in the propagator rather than the boundary states. 
At $g=1.5$ we keep at most 12 phonons and 10 auxiliary bosons. Note that $\hat{H}_\text{aux}$ depends on $\tau$, hence we need to run a separate propagation at every sampled $\tau$. 
We obtain $E_{P_\text{FEP}}$ from the derivative of a cubic spline through $\ln P_\text{FEP}$ and it is converged to $2\times10^{-6} t$ with respect to phonon cutoff, auxiliary boson cutoff, and $\tau$-grid. 

\section{Validating D2-DMC via exact diagonalization} \label{sec:validation_sm}
\begin{figure}[!htbp]
    \centering
    \includegraphics[width=\linewidth]{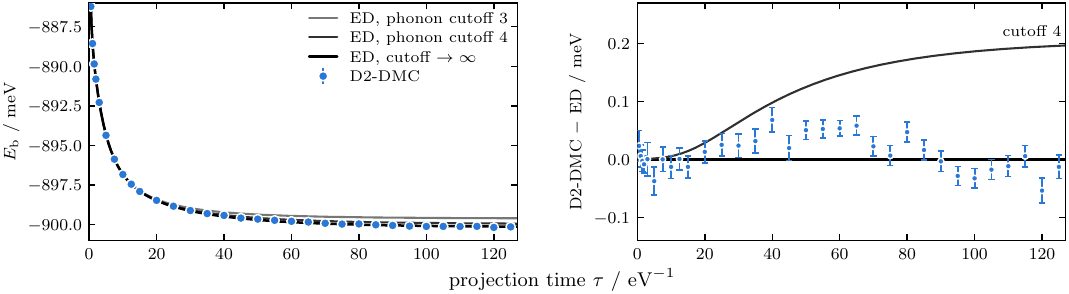}
    \caption{D2-DMC convergence to the ground state along projection time $\tau$ versus deterministic imaginary time evolution via ED. (a) Polaron binding energy versus $\tau$. (b) Difference between D2-DMC and ED extrapolated to $n\to\infty$ binding energies versus $\tau$.}
    \label{fig:ed_validation}
\end{figure}
\begin{figure}[h]
    \centering
    \includegraphics[width=0.7\linewidth]{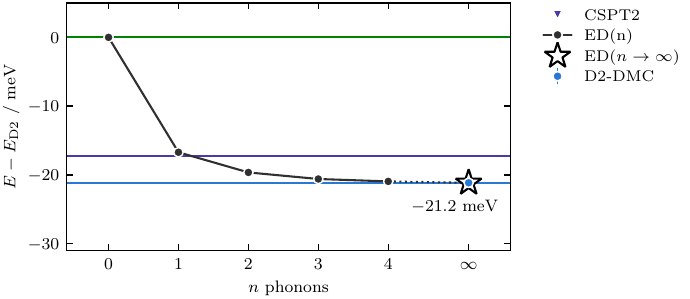}
    \caption{Comparison of ED, CSPT2, and D2-DMC polaron binding energy for the hole polaron in \ce{LiF} on a $3^3$ $\mathbf{k}$-mesh. D2, CSPT2, and ED are taken from Ref.~\onlinecite{baumgarten_scalable_2026}. The D2-DMC energy is taken at $\tau=120$ eV$^{-1}$ and its error bar of $0.15~\mathrm{meV}$ is not visible on the scale of the plot.}
    \label{fig:ed_phonon_cutoff_sm}
\end{figure}

To verify our method, we compare it to an exact imaginary time evolution in a Fock basis, using up to a total boson number $n$ of 4 as a global cutoff. From the resulting energy series in $n$, we approximate an exact diagonalization (ED) reference for the \ce{LiF} hole polaron on the $3^3$ $\mathbf{k}$-mesh. %
The remaining truncation error in $n$ is estimated by assuming that increments in $n$ decay geometrically with the ratio of the ground-state energies, $r=(E_0(4)- E_0(3) ) / (E_0(3) - E_0(2)) = 0.369$,
\begin{equation} \label{eq:n_extrapolated}
    E_\infty(\tau)=E_4(\tau)+\frac{r}{1-r}\,\bigl[E_4(\tau)-E_3(\tau)\bigr].
\end{equation}
This correction is negligible up to $\tau=5~\mathrm{eV}^{-1}$, and the imaginary time evolution is well approximated in a reduced Hilbert space of only a few bosons, as we start from the D2 reference with 0 bosons initially. 
Hence the energy difference $E_0(4)-E_0(3)$, and correspondingly the correction, is small. However, at $\tau=125~\mathrm{eV}^{-1}$ $E_\infty(\tau) - E_4(\tau)$ has grown to $\sim-0.2~\mathrm{meV}$, concluding that ultimately more than four bosons, even in the displaced frame, are necessary to exactly resolve the ground state. 
D2-DMC does not feature a boson number cutoff, and hence resolves this truncation error.
It matches our estimate of $E_\infty(\tau)$ to $0.07$ meV at all sampled projection times.
The convergence of the energy series in $n$ is visualized in \cref{fig:ed_phonon_cutoff_sm}.

\section{Thermodynamic limit} \label{sec:abinitio_sm}

\begin{figure}
    \centering
    \includegraphics[width=\linewidth]{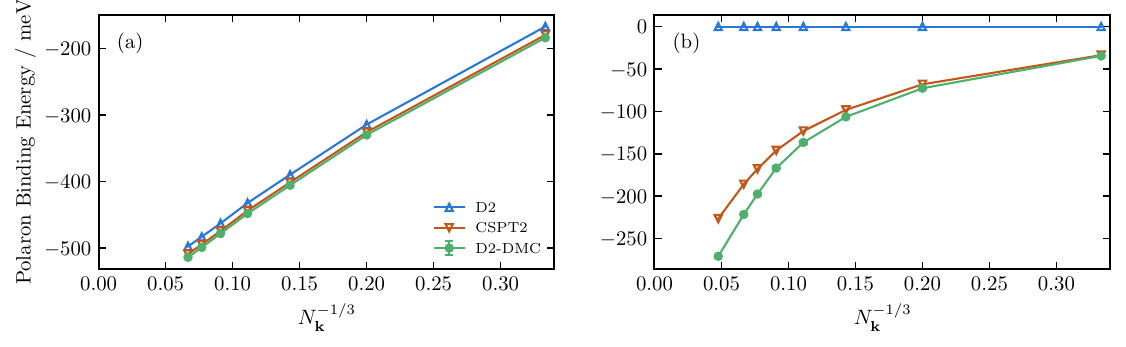}
    \caption{Finite-size extrapolation of polaron binding energy for strongly coupled hole polaron in (a) \ce{NaCl} and (b) the electron polaron in \ce{LiF} in the intermediate coupling regime. Error bars for the D2-DMC curves are not visible on the scale of the plots.}
    \label{fig:ab_intio}
\end{figure}
The D2-DMC energy of the hole polaron in \ce{NaCl}, see \cref{fig:ab_intio}(a), lies below the D2 energy by a $\mathbf{k}$-mesh independent shift, $E_{\mathrm{D2-DMC}} - E_{\mathrm{D2}} \approx -16~\mathrm{meV}$. The strong coupling polaron is hence a coherent cloud plus a small, local correction. The TDL binding energy we obtain for the hole polaron on \ce{NaCl} is $-0.612~\mathrm{eV}$ with a statistical fit error of $2~\mathrm{meV}$. Including the extrapolation uncertainty, we quote $-0.61(1)~\mathrm{eV}$ in the main text.

Since the polaron band for the electron polaron in \ce{LiF} has a finite bandwidth we choose a free electron Bloch wave reference, running D2-DMC in the bare frame effectively. 
Since we still run this system through our D2-DMC code we are limited by the $\mathbf{k}$-mesh size. 
Our analysis is capped at a $\mathbf{k}$-mesh of $21^3$ [\cref{fig:ab_intio}(b)], where our binding energy of $-271.0(1.5)~\mathrm{meV}$ lies within $\approx20~\mathrm{meV}$ of the published FEP-DMC value at $20^3$. The electron polaron is in an intermediate coupling regime, and for a reliable extrapolation to the TDL $21^3$ is too small. Nevertheless, we perform a linear fit, and arrive at an approximate binding energy of $-0.389~\mathrm{eV}$. The remaining discrepancy with the published FEP-DMC number of $-0.408~\mathrm{eV}$ stems from residual finite-size error: a linear fit of the delocalized D2 (dD2) energies of Ref.~\onlinecite{baumgarten_scalable_2026} on the $13^3$, $15^3$, and $21^3$ meshes used here underbinds their converged TDL value by $34~\mathrm{meV}$. 

\section{Computational details} \label{sec:comp_details_sm}
To generate matrix elements for the \ce{LiF} hole Hamiltonian, we used \texttt{Perturbo}, starting from the corresponding intermediate file distributed with Ref.~\onlinecite{luo_first-principles_2025}. This file was generated initially by Luo \emph{et al.} using coarse $8^3$ $\mathbf{k}$- and $\mathbf{q}$-meshes, a plane-wave cutoff of 100~Ry and $a = 4.06$~\AA\ according to the Methods of that work.

The Hamiltonians for the \ce{LiF} conduction band and the \ce{NaCl} valence bands were generated with a \texttt{Quantum ESPRESSO} (QE),~\cite{giannozzi_quantum_2009,giannozzi_advanced_2017} \texttt{Wannier90},~\cite{pizzi_wannier90_2020} and \texttt{Perturbo}~\cite{zhou_perturbo_2021} workflow: Kohn--Sham bands $\varepsilon_{n\mathbf{k}}$ from density functional theory (DFT), phonon frequencies $\omega_{\nu\mathbf{q}}$ and electron--phonon matrix elements $g^\nu_{mn}(\mathbf{k},\mathbf{q})$ from density functional perturbation theory (DFPT),~\cite{baroni_phonons_2001} on coarse $\mathbf{k}$- and $\mathbf{q}$-meshes of $12^3$ for \ce{LiF} and $8^3$ for \ce{NaCl}, using kinetic energy cutoffs of $150~\mathrm{Ry}$ and $90~\mathrm{Ry}$ respectively.

Those coarse matrix elements are Wannier-interpolated~\cite{giustino_electron-phonon_2007} to dense $\mathbf{k}$- and $\mathbf{q}$-meshes of the finite-size ladders in~\cref{fig:binding_energy_size_extrap} of the main text and \cref{fig:ab_intio}. This is possible only after first subtracting the analytical long-range dipole correction from dynamical matrices and electron--phonon interaction vertices, and subsequently adding it back after interpolation.~\cite{verdi_frohlich_2015,sjakste_wannier_2015} We used the PBE functional~\cite{perdew_generalized_1996} with optimized norm-conserving pseudopotentials~\cite{hamann_optimized_2013} for both calculations, \ce{LiF}~\cite{schlipf_optimization_2015} and \ce{NaCl}.~\cite{van_setten_pseudodojo_2018} 
Following the published results,~\cite{luo_first-principles_2025} we chose a lattice constant $a = 4.06$~\AA\: for \ce{LiF}, and relaxed the \ce{NaCl} geometry at PBE level for a lattice constant of $a = 5.698$~\AA. 
We store interpolated couplings in their low-rank decomposition:~\cite{luo_data-driven_2024} for both hole polarons we retain 20 singular vectors, for the \ce{LiF} electron polaron we keep 1255, as in Ref.~\onlinecite{baumgarten_scalable_2026}.

\end{document}